\documentclass[prd,aps,twocolumn,a4paper,showkeys,nofootinbib]{revtex4-1}

\usepackage{graphicx}
\usepackage{mathrsfs}
\usepackage{amsmath,amsfonts,amssymb}
\usepackage{multirow}
\usepackage{comment}
\usepackage{enumitem}
\usepackage{tcolorbox}
\usepackage{bm}
\usepackage{placeins}

\newcommand{\be}{\begin{equation}}
\newcommand{\ee}{\end{equation}}
\newcommand{\bea}{\begin{eqnarray}}
\newcommand{\eea}{\end{eqnarray}}
\newcommand{\bel}{\begin{align}}
\newcommand{\eel}{\end{align}}

\newcommand{\Rs}{\mathcal{R}_s}

\def\half{\frac{1}{2}}

\def\p{\partial}

\def\GMc2{{\rm G M_{\odot} c^{-2}}}

\newcommand{\xtt}[1]{{ \times 10^{{#1}}}}

\usepackage{pifont} 

\usepackage{xspace}
\newcommand{\athena}{\texttt{Athena++}\xspace}
\newcommand{\athenak}{\texttt{AthenaK}\xspace}

\usepackage{color}
\definecolor{cyan}{rgb}{0,0.9,0.9}
\definecolor{orange}{rgb}{0.9,0.5,0}
\definecolor{magenta}{rgb}{1,0,1}
\definecolor{purple}{rgb}{0.8,0.4,0.8}
\definecolor{gray}{rgb}{0.8242,0.8242,0.8242}
\definecolor{light-gray}{gray}{0.95}

\usepackage{hyperref}

\begin{document}

\title{Hybrid constrained-transport entropy-flux-limiter scheme for\\ general-relativistic magnetohydrodynamics}

\author{Talha \surname{Tariq}}
\affiliation{Theoretisch-Physikalisches Institut, Friedrich-Schiller-Universit{\"a}t Jena, 07743 Jena, Germany}
\author{Sebastiano \surname{Bernuzzi}}
\affiliation{Theoretisch-Physikalisches Institut, Friedrich-Schiller-Universit{\"a}t Jena, 07743 Jena, Germany}
\author{William \surname{Cook}}
\affiliation{Mathematical Sciences and STAG Research Centre,
	University of Southampton, Southampton SO17 1BJ, United Kingdom}

\date{\today}

\begin{abstract}
We present an entropy flux limiter (EFL-CT) for general-relativistic magnetohydrodynamics (GRMHD). The scheme combines a standard low-order flux with an unlimited flux based on the full characteristic decomposition of the seven-wave GRMHD system, and hybridizes the electromotive forces of the staggered-mesh constrained-transport method in the same way. We validate EFL-CT against benchmark problems and solvers and demonstrate stable, accurate evolutions of magnetized flows, including configurations with degenerate magnetic fields. The entropy limiter resolves the Riemann fan and retains high-order accuracy for Alfv\'en and rarefaction waves, while reverting to a robust low-order flux near shocks and contact discontinuities. We apply the EFL-CT to simulations of magnetized accretion disks around Kerr black holes. In axisymmetry, EFL-CT sustains magnetorotational instability (MRI) channel modes. In three dimensions it resolves MRI-driven turbulence more accurately and with faster convergence than standard Riemann solvers. The improved accuracy in resolving magnetized flows on comparatively coarse grids can offset the additional cost, making EFL-CT an efficient approach for simulations of magnetized flows in strong gravity.
\end{abstract}

\maketitle

\section{Introduction}
\label{sec:intro}

Extreme astrophysical phenomena, such as accretion onto compact objects, neutron star mergers, and the collapse of massive stars, involve highly dynamical matter flows in strong gravitational fields, requiring a general-relativistic treatment.
In these scenarios, magnetic fields are dynamically important and cannot be neglected. For example, they drive angular momentum transport in accretion disks through the magnetorotational instability (MRI)~\cite{Balbus:1998ja}, power jets from accretion disks around rotating black holes via the Blandford--Znajek mechanism~\cite{Blandford:1977ds}, and shape the electromagnetic counterparts of neutron star mergers~\cite{Bernuzzi:2020tgt}. Simulating these systems requires the solution of the Einstein field equations coupled to general-relativistic magnetohydrodynamics (GRMHD). Three-dimensional simulations, however, are limited by computational resources, and their accuracy depends strongly on resolution. Further, the nonlinearity of the GRMHD equations allows shocks to form and propagate even from smooth initial data. Most current simulations therefore employ conservative formulations of GRMHD and finite-volume, high-resolution shock-capturing schemes, which are at most second-order accurate~\cite{Leveque:2002,Font:2007zz,Marti:1999wi}.

To faithfully capture complex astrophysical flows involving magnetic instabilities and turbulence, high-order methods that also respect the divergence constraint are desirable. High-order methods, however, may suffer from spurious oscillations at discontinuities due to the Gibbs phenomenon~\cite{Suresh:1997} and from a loss of positivity in high-magnetization and high-Lorentz-factor regimes. Several high-order schemes have been proposed for MHD in special and general relativity~\cite{Zanna:2002qr,DelZanna:2007pk,Tchekhovskoy:2007zn,Bucciantini:2010ax,Radice:2012cu,Matur:2026fan}. These schemes often reconstruct the primitive variables at the cell interfaces with high-order, oscillation-free interpolation, such as the piecewise parabolic method (PPM)~\cite{Colella:1982ee,Sekora:2008} or weighted essentially non-oscillatory (WENO) methods~\cite{Liu:1994,Jiang:1996a,Borges:2008a}. The interface values are then used to compute the numerical flux with a Riemann solver, such as the Harten--Lax--van Leer (HLL) solver~\cite{Harten:1983}, its variant with Einfeldt's signal speeds (HLLE)~\cite{Einfeldt:1988}, or its extension that resolves contact and Alfv\'en discontinuities (HLLD)~\cite{Mignone:2008ii}. A particular class of shock-capturing methods are flux-limiting methods~\cite{Leveque:2002}. Their basic idea is to use a local smothness indicator to identify smooth and non-smooth regions and to define a nonlinear numerical limiter that lowers the order of the scheme locally. This may be achieved by hybridizing a robust low-order (LO) numerical flux with a high-order (HO) one, which increases the overall accuracy of the solution while capturing discontinuities and large gradients without spurious oscillations.

The entropy flux limiter (EFL) scheme is a flux-hybridization scheme in which the local entropy production of the flow defines the limiter for the flux hybridization. It is inspired by the entropy-viscosity method~\cite{Guermond:2011} and was implemented as a flux-limiting scheme for relativistic hydrodynamics in~\cite{Guercilena:2016fdl,Doulis:2022vkx}. \citet{Doulis:2022vkx} showed that EFL tracks non-smooth features accurately while keeping high-order accuracy in smooth regions of the flow. For example, EFL captures the sharp surface and the velocity profile of a rotating neutron star, and can deliver high-order convergence of the gravitational-wave phase in neutron star mergers.

In this work, we extend the EFL scheme to GRMHD. Compared with the hydrodynamic case, the magnetohydrodynamic extension introduces two additional challenges. First, the hybridization of the fluxes must maintain the divergence-free constraint on the magnetic field. Second, the HO flux of the EFL scheme is based on the reconstruction of characteristic fluxes~\cite{Bernuzzi:2016pie}, and the characteristic structure of GRMHD is much richer than in hydrodynamics. The Riemann fan comprises seven wave families, including the fast and slow magnetosonic and the Alfv\'en waves, and requires a careful treatment of its degenerate cases~\cite{Anile:1990a,Anton:2009xq}. To control the divergence constraint, we adopt the staggered-mesh constrained-transport (CT) scheme~\cite{Evans:1988a,Gardiner:2005,Gardiner:2007nc} and hybridize the electromotive forces (EMFs) consistently with the fluxes. The HO flux relies on a full characteristic decomposition of the GRMHD system, for which we adopt the renormalized eigenvectors of~\citet{Anton:2009xq}, evaluated in the local orthonormal frame of each cell face~\cite{Anton:2005gi}. We implemented the EFL scheme in the open-source, high-performance code \athena~\cite{Stone:2020,White:2015omx} and in its performance-portable successor \athenak~\cite{Stone:2024,Fields:2024pob}. We test the implementation against standard benchmarks and demonstrate its advantages in a three-dimensional black-hole+disk accretion problem as first astrophysical application.

The paper is structured as follows. In Sec.~\ref{sec:meth} we present the GRMHD equations, the EFL scheme with constrained transport (EFL-CT), and its implementation in \athena and \athenak. Section~\ref{sec:res} presents the tests: one-dimensional special-relativistic MHD (SRMHD) tests, a smooth Alfv\'en wave and shock tubes (Sec.~\ref{sec:res:1d}); two-dimensional SRMHD tests, the relativistic rotor, the cylindrical explosion and the Kelvin--Helmholtz instability (Sec.~\ref{sec:res:2d}); and a magnetized accretion disk around a Kerr black hole, in 2D with \athena and in 3D with \athenak (Sec.~\ref{sec:torus}). We conclude in Sec.~\ref{sec:con}. Appendix~\ref{app:torus_diagnostics} describes the disk analysis and Appendix~\ref{app:torus_cost} gives the computational cost of the 3D runs.

We compare the EFL scheme with the local Lax--Friedrichs (LLF), HLLE and HLLD Riemann solvers of the two codes. In the presentation of the results, we often use a label X-Y to denote the numerical flux X (EFL, LLF, HLLE or HLLD) and the primitive reconstruction method Y (PPM or WENO5Z) associated to the scheme. For EFL, Y is the reconstruction of its LO flux, which is always taken as the LLF. As for the reconstructions, we mostly test WENO5Z in the SRMHD tests, and PPM in the Kelvin--Helmholtz test, and highlight where a certain choice of reconstruction is robust. We adopt the Einstein summation convention over repeated indices, with Greek indices running from $0$ to $3$ and Latin indices from $1$ to $3$, the metric signature $(-,+,+,+)$ and geometrized units with $G = c = 1$; a factor $\sqrt{4\pi}$ is absorbed into the magnetic field.

\section{Method}
\label{sec:meth}

\subsection{Relativistic magnetohydrodynamics}
\label{sec:meth:rmhd}
We consider a perfect fluid coupled to a magnetic field in a spacetime with metric $g_{\mu\nu}$. In ideal GRMHD the fluid is described by the rest-mass density $\rho$, the gas pressure $p_{\mathrm{gas}}$, the specific internal energy $\epsilon$ and the 4-velocity $u^{\mu}$, with the specific enthalpy $h = 1 + \epsilon + p_{\mathrm{gas}}/\rho$. We write $u^{0} = W/\alpha$, with $W$ the Lorentz factor and $\alpha$ the lapse function, and $v^{i} = u^{i}/u^{0}$ for the coordinate three-velocity. In special relativity, $g_{\mu\nu}$ is the flat metric with $\alpha = 1$ and $u^{0} = W$. The magnetic field is defined from the dual Faraday tensor $B^{i} = {}^{\ast}\!F^{i0}$ as measured in the Eulerian frame. The magnetic 4-vector $b^{\mu}$ indicates the magnetic field in the fluid frame and has components
\be
  b^{0} = g_{i\mu}\,B^{i}\,u^{\mu}, \qquad
  b^{i} = \frac{B^{i} + b^{0}\,u^{i}}{u^{0}}.
  \label{eq:bfield_4vec}
\ee
The evolution equations are given by the local conservation of the rest-mass current $J^{\mu} = \rho u^{\mu}$ and of the stress-energy tensor $T^{\mu\nu}$, and by the homogeneous Maxwell equations for ${}^{\ast}\!F^{\mu\nu}$~\cite{Anile:1990a,White:2015omx},
\be
\nabla_{\mu} J^{\mu} = 0, \quad \nabla_{\mu} T^{\mu\nu} = 0, \quad \nabla_{\mu} {}^{\ast}\!F^{\mu\nu} = 0,
\label{eq:evolution_equations}
\ee
where $\nabla_{\mu}$ is the covariant derivative compatible with $g_{\mu\nu}$. Defining the total enthalpy density $w_{\mathrm{tot}} \equiv \rho h + b^{2}$, the total pressure $p_{\mathrm{tot}} \equiv p_{\mathrm{gas}} + \half b^{2}$ and $b^{2} \equiv b^{\lambda} b_{\lambda}$, the stress-energy and the dual Faraday tensor are given by
\be
  T^{\mu\nu} = w_{\mathrm{tot}}\, u^{\mu} u^{\nu} + p_{\mathrm{tot}}\, g^{\mu\nu} - b^{\mu} b^{\nu},
  \label{eq:stress_energy}
\ee
and
\be
  {}^{\ast}\!F^{\mu\nu} = b^{\mu} u^{\nu} - b^{\nu} u^{\mu}.
  \label{eq:dual_maxwell}
\ee
The system~\eqref{eq:evolution_equations} can be written in conservative form~\cite{White:2015omx} as
\be
  \p_{0}\bigl(\sqrt{-g}\,\bm{Q}\bigr)
  + \p_{j}\bigl(\sqrt{-g}\,\bm{F}^{j}\bigr)
  = \sqrt{-g}\,\bm{S},
  \label{eq:system_compact}
\ee
where $g$ is the determinant of $g_{\mu\nu}$, and $\bm{Q}$, $\bm{F}^{j}$ and $\bm{S}$ are the vectors of conserved variables, fluxes and geometric sources, respectively. The conserved variables are
\be
  \bm{Q}
  \;=\;
  \begin{pmatrix}
    D \\[3pt]
    E \\[3pt]
    S_{i} \\[3pt]
    B^{i}
  \end{pmatrix}
  \;=\;
  \begin{pmatrix}
    \rho\, u^{0} \\[3pt]
    w_{\mathrm{tot}}\, u^{0} u_{0} \,-\, b^{0} b_{0} \,+\, p_{\mathrm{tot}} \\[3pt]
    w_{\mathrm{tot}}\, u^{0} u_{i} \,-\, b^{0} b_{i} \\[3pt]
    B^{i}
  \end{pmatrix},
  \label{eq:U_def}
\ee
the fluxes in the $x^{j}$ direction ($j = 1, 2, 3$) are
\be
  \bm{F}^{j}
  \;=\;
  \begin{pmatrix}
    \rho\, u^{j} \\[3pt]
    w_{\mathrm{tot}}\, u^{j} u_{0} \,-\, b^{j} b_{0} \\[3pt]
    w_{\mathrm{tot}}\, u^{j} u_{i} \,-\, b^{j} b_{i} \,+\, p_{\mathrm{tot}}\,\delta^{j}{}_{i} \\[3pt]
    b^{i} u^{j} \,-\, b^{j} u^{i}
  \end{pmatrix},
  \label{eq:F_def}
\ee
where $\delta^{j}{}_{i}$ is the Kronecker delta, and the geometric sources are
\be
  \bm{S}
  \;=\;
  \begin{pmatrix}
    0 \\[3pt]
    \Gamma^{\sigma}{}_{0\mu}\left(
      w_{\mathrm{tot}}\, u^{\mu} u_{\sigma}
      \,-\, b^{\mu} b_{\sigma}
      \,+\, p_{\mathrm{tot}}\,\delta^{\mu}{}_{\sigma}
    \right) \\[3pt]
    \Gamma^{\sigma}{}_{i\mu}\left(
      w_{\mathrm{tot}}\, u^{\mu} u_{\sigma}
      \,-\, b^{\mu} b_{\sigma}
      \,+\, p_{\mathrm{tot}}\,\delta^{\mu}{}_{\sigma}
    \right) \\[3pt]
    0
  \end{pmatrix},
  \label{eq:Sigma_def}
\ee
where $\Gamma^{\sigma}{}_{\mu\nu}$ are the Christoffel symbols of $g_{\mu\nu}$. In addition, the magnetic field satisfies the divergence-free (no-monopole) constraint
\be
  \p_{i}\!\left(\sqrt{-g}\, B^{i}\right) = 0.
  \label{eq:divb}
\ee

Finally, the system~\eqref{eq:system_compact} is closed by an equation of state (EoS) relating the gas pressure $p_{\mathrm{gas}}$ to the rest-mass density $\rho$ and the specific internal energy $\epsilon$. In all tests we adopt the ideal-gas EoS
\be
  p_{\mathrm{gas}} = (\gamma - 1)\,\rho\,\epsilon,
  \label{eq:eos}
\ee
with $\gamma$ the adiabatic index. The specific enthalpy is then $h = 1 + \gamma\,p_{\mathrm{gas}}/[(\gamma - 1)\rho]$.

\subsection{EFL scheme}
\label{sec:meth:efl}

The finite-volume discretization of the conservation law~\eqref{eq:system_compact} around the spatial $i$-th cell is~\footnote{For clarity and without loss of generality, we discard the source terms and restrict to one dimension, $x$.}
\be
\bm{Q}^{n+1}_{i} =\bm{Q}^{n}_{i} - \frac{\Delta t}{\Delta x} ( \hat{f}^{n}_{i+1/2} - \hat{f}^{n}_{i-1/2}),
\label{eq:efl_method:discrete_conserved_laws}
\ee
where $\Delta x = x_{i+1/2} - x_{i-1/2}$ is the cell width, $n$ denotes the time level and $\hat{f}^{n}_{i\pm1/2}$ is the numerical flux through the interface $x_{i\pm1/2}$. To approximate the interface flux we seek a scheme that is high-order accurate in smooth flows and non-oscillatory at shocks and discontinuities. By Godunov's theorem~\cite{Komissarov:1999a,Leveque:2002}, however, a linear monotone scheme is at most first-order accurate, while linear high-order schemes produce spurious oscillations at discontinuities (Gibbs phenomenon). High-order shock-capturing methods therefore resort to nonlinear schemes. In the context of flux-limiting methods, a possible approach is to hybridize a robust LO flux with an HO flux,
\be
  f^{\mathrm{EFL}}_{i+\half} = f^{\mathrm{LO}}_{i+\half}
                    + \theta_{i+\half}\,\left[
                        f^{\mathrm{HO}}_{i+\half} - f^{\mathrm{LO}}_{i+\half}
                      \right],
  \label{eq:flux_hybrid}
\ee
where the flux limiter $\theta \in [0,1]$ weights the two fluxes: $\theta = 1$ gives the HO flux and $\theta = 0$ the LO flux. In the EFL scheme~\cite{Guercilena:2016fdl,Doulis:2022vkx}, $\theta$ is defined by the local entropy production of the flow.

We follow the EFL scheme of~\citet{Doulis:2022vkx} and give the full formulation here for completeness. The entropy of the fluid increases at shocks, so its production can serve as a shock detector that defines the flux limiter $\theta$ in Eq.~\eqref{eq:flux_hybrid}. We introduce an \emph{entropy production function} $\nu$ to measure of the local entropy production, and define the \emph{entropy limiter} at the interface as
\be
  \theta_{i \pm \half}
    = 1 - \half\,(\nu_i + \nu_{i \pm 1}).
  \label{eq:theta}
\ee
To relate $\nu$ to the entropy produced by the flow, we use the specific entropy $s$, whose form depends on the EoS. For the ideal-gas EoS~\eqref{eq:eos} it is, up to a constant,
\be
  s = \log\!\frac{\epsilon}{\rho^{\gamma - 1}} \, .
\ee
By the second law of thermodynamics the entropy of a fluid element cannot decrease, which motivates the \emph{entropy residual} (or entropy-production rate)
\be
  \mathcal{R} = \nabla_{\mu}(\rho s u^{\mu}) \geq 0 \, .
\ee
$\mathcal{R}$ is non-negative and expected to be large in a small region near shocks, ideally $\mathcal{R} \propto \delta(\bm{x} - \bm{x}_s)$, where $\bm{x}_s$ is the position of the shock~\cite{Guercilena:2016fdl}. As long as the flow remains smooth, the perfect-fluid approximation holds and no entropy is produced. Near shocks, the entropy production is nonzero and $s$ increases locally. With the continuity equation in~\eqref{eq:evolution_equations}, $\mathcal{R}$ simplifies to
\be
  \mathcal{R}
    = \nabla_{\mu}(\rho s u^{\mu})
    = s \, \nabla_{\mu}(\rho u^{\mu}) + \rho u^{\mu}\, \nabla_{\mu} s
    = \rho u^{\mu} \, \p_{\mu} s \, .
\ee
Splitting it into temporal and spatial parts and using the coordinate three-velocity $v^{i} = u^{i}/u^{0}$, gives
\be
  \mathcal{R}
    = \rho u^{0}
      \left(\p_t s + v^{i}\p_i s\right).
\ee
Following~\citet{Doulis:2022vkx}, we drop the prefactor $\rho u^{0}$ and define the rescaled entropy residual
\be
  \Rs = \p_t s + v^{i}\, \p_i s.
  \label{eq:entropy_residual}
\ee
Finally, the entropy production function is defined by 
\be
  \nu = \min( c_E \, |\Rs|, 1),
  \label{eq:nu}
\ee
where $c_E$ is a tunable constant. We set $c_E = 1$ in this work.
The entropy production function is capped at $1$ because $\theta$ in Eq.~\eqref{eq:theta} must not become negative.
Note that we will often refer to the entropy production function simply as the ``entropy residual''
when discussing numerical results.

For GRMHD we propose to employ EFL within the CT scheme of \citet{Gardiner:2005}.
As described in detail in Sec.~\ref{sec:meth:ct}, the entropy limiter $\theta_{i+\half}$ is applied also to the two tangential magnetic-field components of the flux at each face, 
\be
  \mathcal{E}^{\mathrm{EFL}}_{i+\half}
    = \mathcal{E}^{\mathrm{LO}}_{i+\half}
    + \theta_{i+\half}\left[\mathcal{E}^{\mathrm{HO}}_{i+\half} - \mathcal{E}^{\mathrm{LO}}_{i+\half}\right],
  \label{eq:emf_hybrid}
\ee
where $\mathcal{E}$ denotes the face-centered EMFs.

\subsection{Numerical implementation}

We implemented the EFL scheme of Sec.~\ref{sec:meth:efl} in \athena~and \athenak, which evolves the GRMHD equations in conservative form with a finite-volume Godunov scheme and staggered-mesh CT~\cite{Evans:1988a,Gardiner:2005,Gardiner:2007nc}. We describe the \athena implementation first and detail a few differences in the \athenak{} implementation in Sec.~\ref{sec:meth:athenak}.

\athena organizes the computations in a task list~\cite{Stone:2020}, to which we added the HO flux and the flux limiter. The limiter is computed once per time step, in the first stage of the Runge--Kutta (RK) integrator, and kept for the later stages. To compute the entropy residual~\eqref{eq:entropy_residual}, we approximate the spatial and temporal derivatives of the specific entropy. The spatial derivative uses a central finite-difference stencil of order $p+1$, where $p$ is the order of the stencil of the interface fluxes. Here we take $p = 5$ and on a uniform Cartesian grid we use the sixth-order central stencil
\be
\begin{split}
  (\partial_x s)_i = \frac{1}{\Delta x} \Big[
      &\tfrac{3}{4}\left(s_{i+1} - s_{i-1}\right)
      - \tfrac{3}{20}\left(s_{i+2} - s_{i-2}\right) \\
      &+ \tfrac{1}{60}\left(s_{i+3} - s_{i-3}\right) \Big]
    + \mathcal{O}(\Delta x^{6}).
\end{split}
\ee
The derivatives along $y$ and $z$ are analogous. On the logarithmic radial grid employed in the 2D disk simulations, we use the corresponding six-point derivative for a non-uniform grid. For the time derivative we use the third-order backward stencil, which requires the entropy at three previous time levels,
\be
\begin{split}
  (\partial_t s)^{n} = \frac{1}{\Delta t} \Big[
      &\tfrac{11}{6} s^{n} - 3 s^{n-1} \\
      &+ \tfrac{3}{2} s^{n-2} - \tfrac{1}{3} s^{n-3} \Big]
    + \mathcal{O}(\Delta t^{3}).
\end{split}
\ee
At start-up, before these time levels are available, the scheme uses the LO flux or a lower-order time derivative.

For the LO flux $f^{\mathrm{LO}}$ in Eq.~\eqref{eq:flux_hybrid} we use the native LLF flux of \athena~\cite{White:2015omx},
\be
  f^{\mathrm{LLF}}_{i+\half}
    = \half\!\left[f^{L} + f^{R} - a\,(Q^{R} - Q^{L})\right],
\ee
where $a$ is the largest absolute fast magnetosonic speed of the left and right states at the interface $i + \half$, and $f^{L,R}$ and $Q^{L,R}$ are the physical fluxes and conserved variables of these states. The interface states are obtained by non-oscillatory reconstruction of the primitive variables from the cell centers. The LO flux of EFL can use any reconstruction of \athena, e.g., PPM~\cite{Colella:1982ee,Sekora:2008}, WENO5~\cite{Jiang:1996a} or WENO5Z~\cite{Borges:2008a}.

\subsubsection{High-order flux and frame transformation}
\label{sec:meth:ho}

For the HO flux in Eq.~\eqref{eq:flux_hybrid} we use the Rusanov (local Lax--Friedrichs) flux splitting with characteristic reconstruction, e.g.~\cite{Jiang:1996a,Mignone:2010br,Bernuzzi:2016pie}, which we added to \athena. It exploits the characteristic structure of the hyperbolic system~\cite{Font:2007zz}, i.e., its eigenvalues and eigenvectors, and reconstructs the characteristic fields. At each interface $i + \half$ we obtain the primitive variables by averaging neighboring cells $i$ and $i+1$ arithmetically. The averaged state gives the left and right eigenvectors $\bm{L}^{(k)}_{i+\half}$ and $\bm{R}^{(k)}_{i+\half}$,  and the left eigenvectors project the right- and left-going parts of the flux onto the characteristic fields,
\be
  \hat{F}^{(k)\pm}_{(i+\half), S}
    = \half \, \bm{L}^{(k)}_{i+\half}
      \cdot \left(\bm{f}_S \pm a^{(k)} \bm{Q}_S\right),
\ee
where the stencil $S = \{i-2, \dots, i+3\}$ contains the six cells needed by the fifth-order reconstruction and $a^{(k)}$ is the maximum absolute value of the $k$-th characteristic speed over the stencil. The characteristic fluxes are then reconstructed at the interface,
\be
  \hat{F}^{(k)\pm}_{i+\half}
    = \operatorname{Rec}\!\left[\hat{F}^{(k)\pm}_{(i+\half), S}\right].
\ee
For the right-going part we use the fifth-order upwind-biased linear stencil (the WENO5 stencil with its optimal weights, which are unlimited),
\be
\begin{split}
  \hat{F}^{(k)+}_{i+\half} = \frac{1}{60}\Big(
     &2\hat{F}^{(k)+}_{i-2} - 13\hat{F}^{(k)+}_{i-1} + 47\hat{F}^{(k)+}_{i} \\
     &+ 27\hat{F}^{(k)+}_{i+1} - 3\hat{F}^{(k)+}_{i+2}\Big),
\end{split}
  \label{eq:cs5_stencil}
\ee
and its mirror image, on the cells $i-1, \dots, i+3$, for the left-going part. On the logarithmic radial grid employed for the 2D disk simulations we use the corresponding weights for a non-uniform grid~\cite{Mignone:2014}. Finally, the reconstructed characteristic fluxes at the interface $i + \half$ are projected back using the right eigenvectors,
\be
  \bm{f}^{\mathrm{HO}}_{i+\half}
    = \sum_k \left(\hat{F}^{(k)+}_{i+\half}
                 + \hat{F}^{(k)-}_{i+\half}\right)\bm{R}^{(k)}_{i+\half}.
\ee
The eigenvectors used in the characteristic projection are based on the renormalized conserved-variable formulation of~\citet{Anton:2009xq}. The latter handles the degenerate cases such as type I ($B^{n} = 0$) and type II ($B^{t} = 0$). Since this eigendecomposition is defined for SRMHD, we apply the HO flux to general-relativistic problems with the frame transformation of~\citet{Anton:2005gi}, which is part of \athena~\cite{White:2015omx}.

The frame transformation of~\citet{Anton:2005gi} computes the flux at each interface $i + \half$ in a local orthonormal frame built from the metric at the face, in which the components of the metric are those of the Minkowski metric $\eta_{\mu\nu}$. We transform the 4-velocity and the magnetic field of the six-point stencil around the interface into this frame, because the characteristic projection acts on the whole stencil. The eigenvectors are then computed from the average of the primitive variables in the two cells adjacent to the interface. After the projection and the reconstruction, the flux is transformed back to the coordinate frame. The transformation of~\citet{Anton:2005gi} is pointwise; applying it to the whole stencil introduces a residual error that scales with the variation of the metric across the stencil and converges away with resolution.

\subsubsection{Constrained transport}
\label{sec:meth:ct}

The CT scheme maintains the divergence-free constraint~\eqref{eq:divb} at every time step. We first summarize the CT algorithm of \athena~\cite{Evans:1988a,Gardiner:2005,Gardiner:2007nc,Stone:2008mh,Stone:2020} and then describe how the EFL hybridization of the fluxes and EMFs is integrated with it. CT works on a staggered mesh: the magnetic-field components $B^{x,y,z}$ are stored on the corresponding cell faces and the EMF components $\mathcal{E}^{x,y,z}$ on the cell edges. The face-integrated magnetic fluxes evolve by the integral form of Faraday's law,
\be
  \frac{d}{dt}\int_S \bm{B} \cdot d\bm{A}
    = -\oint_{\p S} \bm{\mathcal{E}} \cdot d\bm{l},
  \label{eq:faraday_integral}
\ee
which in discrete form reads
\be
  B^{n+1}_{\rm face}
    = B^{n}_{\rm face}
    - \frac{\Delta t}{A_{\rm face}}
      \sum_{\ell \in \p(\rm face)} s_\ell\, L_\ell\, \mathcal{E}_\ell,
  \label{eq:ct_update}
\ee
where $A_{\rm face}$ is the face area, $L_\ell$ the length of the edge $\ell$ bordering the face, $s_\ell = \pm 1$ its orientation and $\mathcal{E}_\ell$ the EMF on that edge. The discrete divergence $(\nabla \cdot \bm{B})_{\rm cell} \propto \sum_{\rm faces} \pm A_{\rm face} B_{\rm face}$, with outward normals, is preserved exactly by Eq.~\eqref{eq:ct_update}, because every edge EMF enters the updates of two faces of the cell with opposite signs, so the contributions cancel. This is the discrete version of $\nabla \cdot (\nabla \times \bm{\mathcal{E}}) = 0$. The edge EMFs are constructed from the face EMFs given by the Riemann solver. The numerical flux at each face contains the two tangential magnetic-field components, which are, up to a sign, the two EMF components tangential to the face,
\be
  F^{x}[B^{y}] = -\mathcal{E}^{z}_{\rm face},
  \qquad
  F^{x}[B^{z}] = +\mathcal{E}^{y}_{\rm face},
\ee
and cyclically for the $y$- and $z$-interfaces. Each edge is shared by four faces, so the Riemann solver gives four estimates of its EMF. \athena combines them into one edge EMF with the upwind interpolation of~\cite{Gardiner:2005,Gardiner:2007nc}: the average of the four face EMFs plus a correction from the differences between the face EMFs and the EMFs at the centers of the upwind cells. The upwind weight $w^{\rm CT}_{\rm face} \in [0,1]$, which selects the upwind cell of each face, is a smoothed step function of the density flux through the face. The edge EMF is then used in Eq.~\eqref{eq:ct_update} to update the face-centered field.

\subsubsection{EFL hybridization of fluxes and EMFs}
\label{sec:meth:efl_ct}

Since the CT upwind weights $w^{\rm CT}_{\rm face}$ encode the upwind direction of the flow at the face, they must be consistent with the flux that is actually applied there. We therefore compute $w^{\rm CT}_{\rm face}$ from the hybridized density flux, so that the upwind bias of the edge EMFs reflects the actual flow direction. A single sub-step of the time integrator, Eq.~\eqref{eq:efl_method:discrete_conserved_laws}, proceeds as follows:
\begin{enumerate}[leftmargin=1.6em, itemsep=0.15em]
  \item In the first sub-step of each time step, compute $s$, $\Rs$, $\nu$ and the limiter $\theta_{i+\half}$ (Sec.~\ref{sec:meth:efl}).
  \item Reconstruct the primitive variables at each cell face from the cell-centered values.
  \item Compute the LO (LLF) flux $f^{\mathrm{LO}}$ and the corresponding face EMFs $\mathcal{E}^{\mathrm{LO}}_{\rm face}$ at each face.
  \item Compute the HO flux $f^{\mathrm{HO}}$ and $\mathcal{E}^{\mathrm{HO}}_{\rm face}$ from the cell-centered values (Sec.~\ref{sec:meth:ho}). If the HO flux is not finite, the face keeps the LO flux.
  \item Hybridize the fluxes and face EMFs at each interface with Eqs.~\eqref{eq:flux_hybrid} and~\eqref{eq:emf_hybrid}, using the limiter $\theta_{i+\half}$.
  \item Compute the weights $w^{\rm CT}_{\rm face}$ from the hybridized density flux.
  \item Construct the edge EMFs from the hybridized face EMFs with the upwind weights $w^{\rm CT}_{\rm face}$.
  \item Update the face-centered field with Eq.~\eqref{eq:ct_update}.
  \item Update the cell-centered conserved variables with the hybridized fluxes $f^{\mathrm{EFL}}$.
  \item Average the face-centered field to the cell centers and recover the primitive variables from the conserved ones.
\end{enumerate}

\subsubsection{Implementation in \athenak}
\label{sec:meth:athenak}
\athenak~\cite{Stone:2024} is the performance-portable successor of \athena, which runs on GPUs. We implemented the EFL scheme as a run-time option of its GRMHD solver~\cite{Fields:2024pob}, which we use for the 3D disk simulations and for comparison in some tests. The implementation follows Secs.~\ref{sec:meth:efl}--\ref{sec:meth:efl_ct}: the same entropy residual, limiter and LO (LLF) flux, the same characteristic HO flux evaluated in the local orthonormal frame of each face, and consistent hybridization of the fluxes and face EMFs.

The CT scheme of \athenak upwinds the edge EMFs with the sign of the hybridized density flux instead of the weight $w^{\rm CT}_{\rm face}$, and corrects the edge EMFs at mesh-refinement boundaries with restricted values, so that the divergence-free constraint holds to round-off on its nested grids. \athenak also provides a first-order flux correction~\cite{Stone:2024}: if the high-order update of a cell would require a floor, or would bring its conserved rest-mass or energy density outside the range of values in the cell and its neighbors before the update, the fluxes on its faces are replaced by LLF fluxes with first-order (piecewise-constant) reconstruction.

\section{Results}
\label{sec:res}

\begin{table}[!t]
  \centering
  \caption{RMS $L_1$ error over the eight primitive variables ($\rho$, $v^{i}$, $p_{\mathrm{gas}}$, $B^{i}$) for the circularly polarized Alfv\'en wave test of~\citet{DelZanna:2007pk} after one wave period, for the 1D setup on $[0, 2\pi]$ and the 2D diagonal setup on $[0, 2\pi]^{2}$: error and convergence order $q(N) = \log_{2}[L_{1}(N/2)/L_{1}(N)]$ for each scheme and resolution $N$.}
  \label{tab:cpaw:convergence}
  \begin{tabular}{l c c c c c}
    \hline\hline
      & & \multicolumn{2}{c}{1D}
      & \multicolumn{2}{c}{2D} \\
    \cline{3-4} \cline{5-6}
    Method & $N$ & $L_{1}$ error & $L_{1}$ order & $L_{1}$ error & $L_{1}$ order \\
    \hline
    EFL-    &   16 & $4.90\xtt{-4}$ & --     & $1.05\xtt{-2}$ & --     \\
    WENO5Z  &   32 & $1.60\xtt{-5}$ & $4.94$ & $2.55\xtt{-3}$ & $2.04$ \\
            &   64 & $5.08\xtt{-7}$ & $4.98$ & $6.36\xtt{-4}$ & $2.00$ \\
            &  128 & $1.59\xtt{-8}$ & $4.99$ & $1.59\xtt{-4}$ & $2.00$ \\
    \hline
    HLLD-   &   16 & $2.51\xtt{-3}$ & --     & $1.24\xtt{-2}$ & --     \\
    PPM     &   32 & $3.41\xtt{-4}$ & $2.88$ & $2.88\xtt{-3}$ & $2.11$ \\
            &   64 & $6.67\xtt{-5}$ & $2.35$ & $7.09\xtt{-4}$ & $2.02$ \\
            &  128 & $1.55\xtt{-5}$ & $2.10$ & $1.76\xtt{-4}$ & $2.01$ \\
    \hline
    HLLD-   &   16 & $1.05\xtt{-3}$ & --     & $1.12\xtt{-2}$ & --     \\
    WENO5Z  &   32 & $2.39\xtt{-4}$ & $2.13$ & $2.80\xtt{-3}$ & $2.00$ \\
            &   64 & $6.05\xtt{-5}$ & $1.99$ & $7.03\xtt{-4}$ & $1.99$ \\
            &  128 & $1.51\xtt{-5}$ & $2.00$ & $1.76\xtt{-4}$ & $2.00$ \\
    \hline
    LLF-    &   16 & $1.23\xtt{-3}$ & --     & $1.12\xtt{-2}$ & --     \\
    WENO5Z  &   32 & $2.38\xtt{-4}$ & $2.37$ & $2.80\xtt{-3}$ & $2.00$ \\
            &   64 & $6.04\xtt{-5}$ & $1.98$ & $7.03\xtt{-4}$ & $1.99$ \\
            &  128 & $1.51\xtt{-5}$ & $2.00$ & $1.76\xtt{-4}$ & $2.00$ \\
    \hline\hline
  \end{tabular}
\end{table}

\begin{table*}[!t]
  \centering
  \caption{Initial conditions of the SRMHD shock-tube tests 1, 2 and 5 of~\citet{Balsara:2001tvd} (Ba1, Ba2, Ba5). All three are initialized on $x \in [-\half, \half]$ with a discontinuity at $x = 0$ and evolved to the final time $t_{\rm f}$ with outflow boundary conditions, an RK3 time integrator and a CFL factor of $0.25$; $\gamma$ is the adiabatic index. The left ($L$) and right ($R$) states apply for $x < 0$ and $x > 0$, respectively.}
  \label{tab:shocktubes:ic}
  \begin{tabular}{l c c c c c c c c c c c}
    \hline\hline
    Test & $\gamma$ & $t_{\rm f}$ & State &
      $\rho$ & $p_{\mathrm{gas}}$ & $v^{x}$ & $v^{y}$ & $v^{z}$ &
      $B^{x}$ & $B^{y}$ & $B^{z}$ \\
    \hline
    \multirow{2}{*}{Ba1}
      & \multirow{2}{*}{$2$}   & \multirow{2}{*}{$0.4$}
      & $L$ & $1$     & $1$    & $0$      & $0$      & $0$     & $0.5$ & $+1$   & $0$   \\
      & & & $R$ & $0.125$ & $0.1$  & $0$      & $0$      & $0$     & $0.5$ & $-1$   & $0$   \\
    \hline
    \multirow{2}{*}{Ba2}
      & \multirow{2}{*}{$5/3$} & \multirow{2}{*}{$0.4$}
      & $L$ & $1$     & $30$   & $0$      & $0$      & $0$     & $5$   & $+6$   & $+6$  \\
      & & & $R$ & $1$     & $1$    & $0$      & $0$      & $0$     & $5$   & $+0.7$ & $+0.7$ \\
    \hline
    \multirow{2}{*}{Ba5}
      & \multirow{2}{*}{$5/3$} & \multirow{2}{*}{$0.55$}
      & $L$ & $1.08$  & $0.95$ & $+0.4$   & $+0.3$   & $+0.2$  & $2$   & $+0.3$ & $+0.3$ \\
      & & & $R$ & $1$     & $1$    & $-0.45$  & $-0.2$   & $+0.2$  & $2$   & $-0.7$ & $+0.5$ \\
    \hline\hline
  \end{tabular}
\end{table*}

\subsection{1D special-relativistic problems}
\label{sec:res:1d}

\subsubsection{Circularly polarized Alfv\'en wave}
\label{sec:res:1d:CPAW}

As a first check of the convergence of the EFL scheme on smooth flow, we use the large-amplitude circularly polarized Alfv\'en wave test of~\citet{DelZanna:2007pk}, also discussed in~\cite{Beckwith:2011iy}. An Alfv\'en wave travels through a periodic domain with a uniform background field. These waves are exact solutions of the SRMHD equations, so the error can be measured after each wave period against the initial conditions
\begin{align}
  B^{y}(x) &= \eta\, B_0\, \cos(k x),   &
  B^{z}(x) &= \eta\, B_0\, \sin(k x), \\
  v^{y}(x) &= -v_A\, B^{y} / B_0,       &
  v^{z}(x) &= -v_A\, B^{z} / B_0.
\end{align}
We set amplitude $\eta = 1$, wavenumber $k = 1$, and Alfv\'en speed
\be
  v_A^{2} =
  \frac{B_0^{2} / \left[\rho h + B_0^{2}(1 + \eta^{2})\right]}
       {\half \left(1 + \sqrt{1 - \bigl(2\eta B_0^{2} /
        [\rho h + B_0^{2}(1 + \eta^{2})]\bigr)^{2}}\right)},
  \label{eq:cpaw_va}
\ee
with $\rho = p_{\mathrm{gas}} = 1$, $B^{x} = B_0 = 1$ and $\gamma = 4/3$.

\begin{figure}[!t]
  \centering
  \includegraphics[width=0.99\columnwidth]{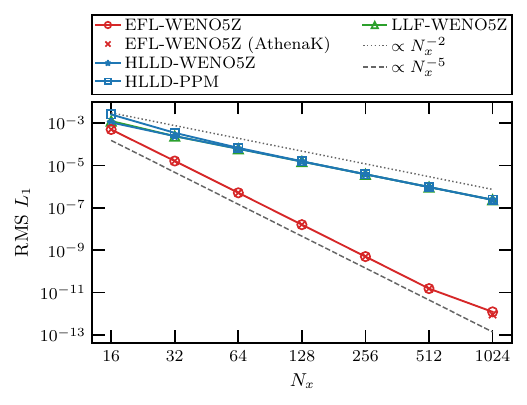}
  \caption{RMS $L_1$ error of the primitive variables for the smooth 1D circularly polarized Alfv\'en wave~\cite{DelZanna:2007pk} after one wave period, $t = 2\pi / v_A$, against the resolution $N_x$, for EFL-WENO5Z (\athena and \athenak), HLLD-WENO5Z, HLLD-PPM and LLF-WENO5Z. The dotted and dashed lines show second- and fifth-order slopes.}
  \label{fig:cpaw:1d}
\end{figure}

Alfv\'en waves are incompressible, so the entropy residual $\nu$ remains effectively zero and only the HO flux contributes. This makes the test a measure of the HO accuracy in smooth flow. Figure~\ref{fig:cpaw:1d} shows the convergence of the root-mean-square (RMS) $L_1$ error in 1D, $\big[\tfrac{1}{8}\sum_w (L_1^w)^2\big]^{1/2}$, where $L_1^w$ is the volume-averaged absolute error of $w \in \{\rho, v^x, v^y, v^z, p_{\rm gas}, B^x, B^y, B^z\}$ with respect to the initial state, after one wave period $T = 2\pi/v_A$. These runs use a RK4 time integrator with a Courant--Friedrichs--Lewy (CFL) factor of $0.3$.
Table~\ref{tab:cpaw:convergence} lists the errors and convergence orders of the tests.
The EFL scheme is the most accurate and converges at fifth order until it reaches round-off at $N_x = 1024$. The time error of the RK4 remains subdominant.

\begin{figure}[!t]
  \centering
  \includegraphics[width=0.99\columnwidth]{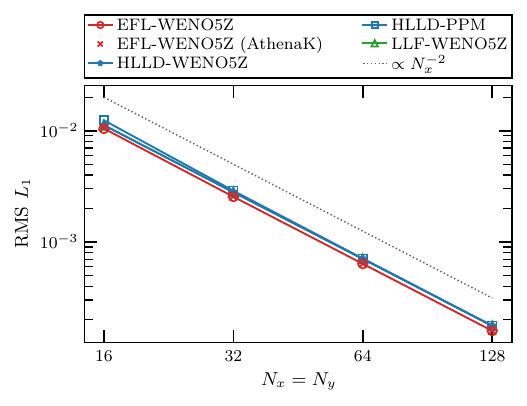}
  \caption{RMS $L_1$ error of the primitive variables for the 2D circularly polarized Alfv\'en wave~\cite{DelZanna:2007pk} propagating along the diagonal $(1,1)/\sqrt{2}$, after one wave period along the diagonal, $t = \pi\sqrt{2}/v_A$, against the resolution $N_x = N_y$; schemes as in Fig.~\ref{fig:cpaw:1d}. The dotted line shows a second-order slope.}
  \label{fig:cpaw:2d}
\end{figure}

We also perform a 2D version of the test, with the same background state but the wave propagating along the diagonal $(1,1)/\sqrt{2}$ of the periodic domain $[0, 2\pi]^{2}$.
Figure~\ref{fig:cpaw:2d} shows the convergence of the RMS $L_1$ error at resolutions $N_x = N_y \in \{16, 32, 64, 128\}$, with a CFL factor of $0.5$. Table~\ref{tab:cpaw:convergence} lists the errors and convergence orders of the tests. All schemes  converge at second order since the error associated to the second-order CT scheme dominates. The EFL is about ${\sim}$10\% more accurate at every resolution. The 2D test confirms that the HO flux based on characteristic reconstruction improves the accuracy in smooth flow.

\subsubsection{Shock tubes}

\paragraph{Brio--Wu shock tube.}
We now consider standard one-dimensional SRMHD Riemann problems to demonstrate the shock-capturing capability of the EFL scheme. The first is the shock tube of Brio \& Wu~\cite{Brio:1988} in its relativistic version (test 1 of~\citet{Balsara:2001tvd}); its left and right states, including $\gamma$, are listed in Table~\ref{tab:shocktubes:ic}.

\begin{figure*}[!t]
  \centering
  \includegraphics[width=0.99\textwidth]{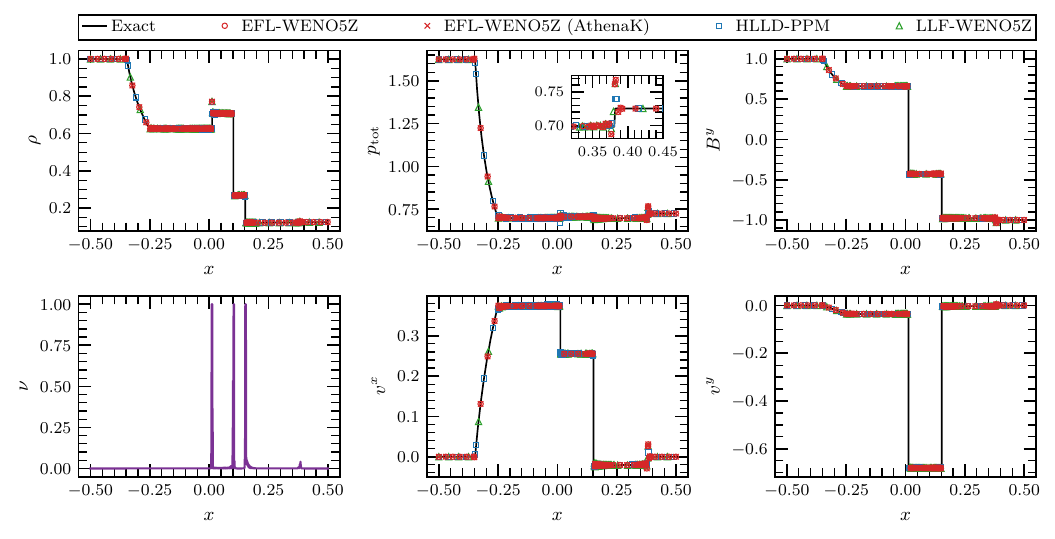}
  \caption{Brio--Wu shock tube~\cite{Brio:1988,Balsara:2001tvd} at $t = 0.4$ with $N_x = 1600$. Top: rest-mass density $\rho$, total pressure $p_{\mathrm{tot}}$ (inset: $0.33 \le x \le 0.46$) and tangential magnetic field $B^{y}$; bottom: entropy residual $\nu$ of the \athena EFL run, and three-velocity components $v^{x}$ and $v^{y}$. Markers: EFL-WENO5Z with \athena (red $\circ$) and \athenak (red $\times$), HLLD-PPM (blue $\square$) and LLF-WENO5Z (green $\triangle$); the solid black line is the exact solution~\cite{Giacomazzo:2005jy}.}
  \label{fig:ba1:prim}
\end{figure*}

Figure~\ref{fig:ba1:prim} shows the solution at $t = 0.4$, compared with the exact solution of the Riemann solver of Giacomazzo \& Rezzolla~\cite{Giacomazzo:2005jy}. The initial discontinuity evolves into a left-going fast rarefaction and compound wave, a contact discontinuity, and a right-going slow shock and fast rarefaction. The exact solver resolves the compound wave as a slow shock, so we restrict ourselves to the qualitative features of the solution. All schemes capture all features of the exact solution, with small overshoots at the head of the right-going fast rarefaction (inset). The entropy residual (bottom-left panel) identifies the left-moving compound wave, consisting of a slow shock and an attached rarefaction, the contact discontinuity and the right-moving slow shock, where EFL switches to the LO flux. The left-going fast rarefaction, instead, does not activate the entropy residual ($\nu \lesssim 10^{-4}$) and is captured with the HO flux.

\paragraph{Blast wave.}
\citet{Balsara:2001tvd} presented several Riemann problems that are used as benchmarks for numerical schemes. We consider his blast wave (test 2), initialized with a strong pressure jump at $x = 0$ (see Table~\ref{tab:shocktubes:ic}), and evolve it to $t = 0.4$.

\begin{figure*}[!t]
  \centering
  \includegraphics[width=0.99\textwidth]{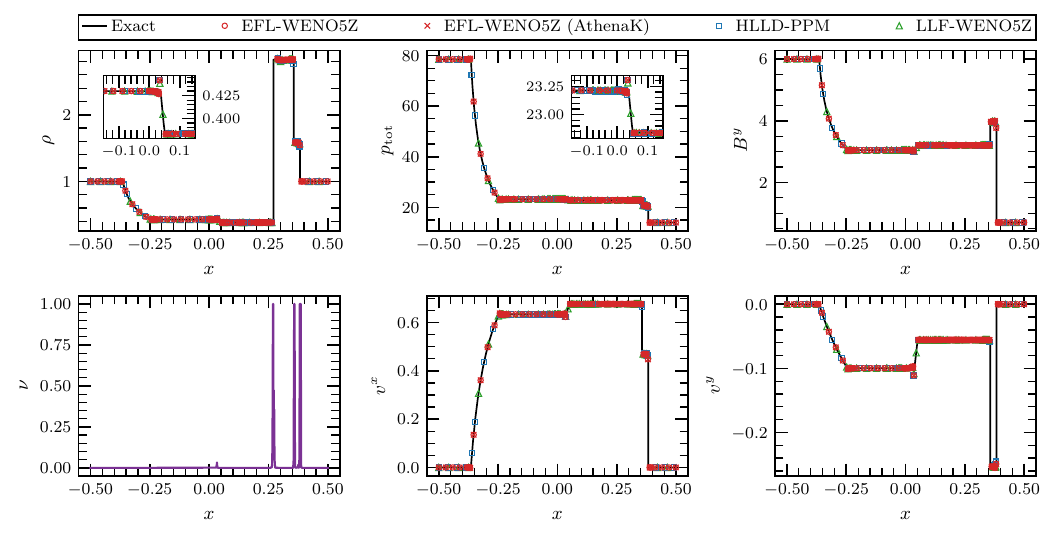}
  \caption{Blast wave (test 2 of~\citet{Balsara:2001tvd}) at $t = 0.4$ with $N_x = 1600$. Top: rest-mass density $\rho$ and total pressure $p_{\mathrm{tot}}$ (insets: $-0.12 \le x \le 0.12$) and tangential magnetic field $B^{y}$; bottom: entropy residual $\nu$ of the \athena EFL run, and three-velocity components $v^{x}$ and $v^{y}$. Markers as in Fig.~\ref{fig:ba1:prim}; the solid black line is the exact solution~\cite{Giacomazzo:2005jy}.}
  \label{fig:ba2:prim}
\end{figure*}

Figure~\ref{fig:ba2:prim} shows the initial discontinuity splitting into left-going fast and slow rarefactions, a contact discontinuity, and right-going slow and fast shocks. Again, all schemes capture the features of the exact solution. The entropy residual tracks the shocks and the contact discontinuity and switches in both cases to the LO flux there (more below). Table~\ref{tab:ba2:convergence} shows the convergence of the RMS $L_1$ error over $\{\rho,\, p_{\mathrm{tot}},\, v^{x},\, v^{y},\, B^{y}\}$. For this shock-dominated solution all schemes converge at about first order. EFL has the highest convergence rate; it is as accurate as HLLD-PPM at $N = 800$ and more accurate at higher resolution, while LLF-WENO5Z has the smallest errors at all resolutions.

\begin{table}[!t]
  \centering
  \caption{RMS $L_1$ error over $\{\rho, p_{\mathrm{tot}}, v^{x}, v^{y}, B^{y}\}$ for the blast wave of~\citet{Balsara:2001tvd} and convergence order $q$ (Table~\ref{tab:cpaw:convergence}).}
  \label{tab:ba2:convergence}
  \begin{tabular}{l c c c}
    \hline\hline
    Method & $N$ & $L_{1}$ error & $L_{1}$ order \\
    \hline
    EFL-WENO5Z  &  400 & $4.53\xtt{-2}$ & --     \\
                &  800 & $2.27\xtt{-2}$ & $0.99$ \\
                & 1600 & $1.07\xtt{-2}$ & $1.08$ \\
                & 3200 & $5.02\xtt{-3}$ & $1.10$ \\
    \hline
    HLLD-PPM    &  400 & $4.29\xtt{-2}$ & --     \\
                &  800 & $2.29\xtt{-2}$ & $0.90$ \\
                & 1600 & $1.23\xtt{-2}$ & $0.90$ \\
                & 3200 & $6.95\xtt{-3}$ & $0.82$ \\
    \hline
    LLF-WENO5Z  &  400 & $3.30\xtt{-2}$ & --     \\
                &  800 & $1.80\xtt{-2}$ & $0.88$ \\
                & 1600 & $8.82\xtt{-3}$ & $1.03$ \\
                & 3200 & $4.32\xtt{-3}$ & $1.03$ \\
    \hline\hline
  \end{tabular}
\end{table}

\paragraph{Generic shock tube.}
Next, we consider the generic Riemann problem of~\citet{Balsara:2001tvd} (test 5). Its initial conditions (see Table~\ref{tab:shocktubes:ic}) let all seven MHD waves emerge from the discontinuity, which tests whether EFL resolves the full wave structure of SRMHD. We evolve the solution until $t = 0.55$.

\begin{figure*}[!t]
  \centering
  \includegraphics[width=0.99\textwidth]{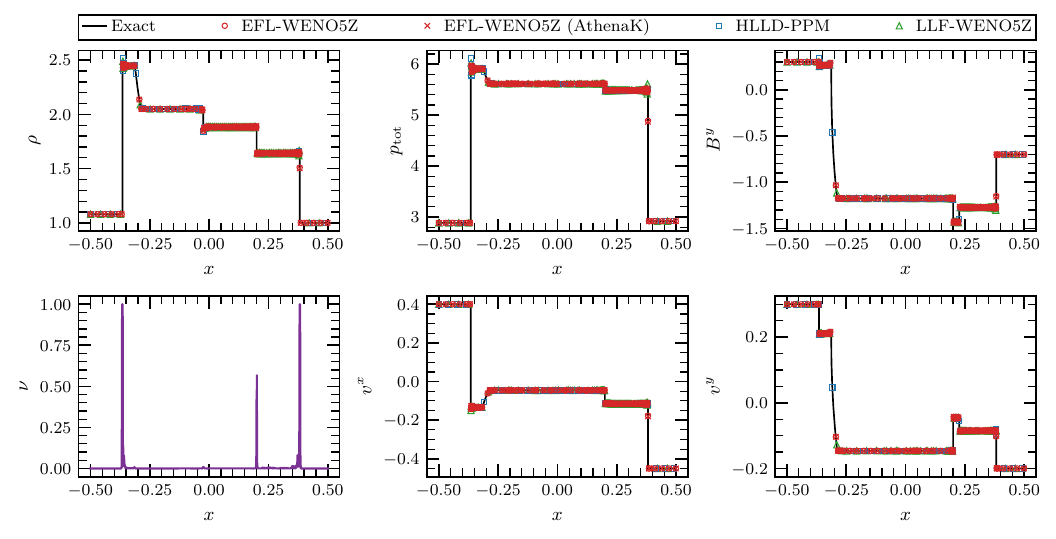}
  \caption{Generic shock tube (test 5 of~\citet{Balsara:2001tvd}) at $t = 0.55$ with $N_x = 1600$. Top: rest-mass density $\rho$, total pressure $p_{\mathrm{tot}}$ and tangential magnetic field $B^{y}$; bottom: entropy residual $\nu$ of the \athena EFL run, and three-velocity components $v^{x}$ and $v^{y}$. Markers as in Fig.~\ref{fig:ba1:prim}; the solid black line is the exact solution~\cite{Giacomazzo:2005jy}.}
  \label{fig:ba5:prim}
\end{figure*}

\begin{table}[!t]
  \centering
  \caption{RMS $L_1$ error over $\{\rho, p_{\mathrm{tot}}, v^{x}, v^{y}, B^{y}\}$ for the generic shock tube of~\citet{Balsara:2001tvd} and convergence order $q$ (Table~\ref{tab:cpaw:convergence}).}
  \label{tab:ba5:convergence}
  \begin{tabular}{l c c c}
    \hline\hline
    Method & $N$ & $L_{1}$ error & $L_{1}$ order \\
    \hline
    EFL-WENO5Z  &  400 & $6.02\xtt{-3}$ & --     \\
                &  800 & $3.77\xtt{-3}$ & $0.67$ \\
                & 1600 & $2.10\xtt{-3}$ & $0.84$ \\
                & 3200 & $1.42\xtt{-3}$ & $0.56$ \\
    \hline
    HLLD-PPM    &  400 & $8.44\xtt{-3}$ & --     \\
                &  800 & $4.57\xtt{-3}$ & $0.89$ \\
                & 1600 & $2.22\xtt{-3}$ & $1.04$ \\
                & 3200 & $1.24\xtt{-3}$ & $0.84$ \\
    \hline
    LLF-WENO5Z  &  400 & $7.09\xtt{-3}$ & --     \\
                &  800 & $4.25\xtt{-3}$ & $0.74$ \\
                & 1600 & $2.31\xtt{-3}$ & $0.88$ \\
                & 3200 & $1.40\xtt{-3}$ & $0.72$ \\
    \hline\hline
  \end{tabular}
\end{table}

Figure~\ref{fig:ba5:prim} compares the schemes with the exact solution: all of them resolve the left-going fast shock, Alfv\'en wave and slow rarefaction, the contact discontinuity, and the right-going slow shock, Alfv\'en discontinuity and fast shock.
The entropy residual shown in Fig.~\ref{fig:ba5:prim} demonstrates that the limiter identifies and tracks all fast and slow shocks. Unlike in the blast wave, however, it is almost zero at the contact discontinuity. Indeed, there is no entropy production at the contact discontinuity, and Eq.~\eqref{eq:entropy_residual} correctly gives a small entropy residual there. In the blast wave tests, the comparatively larger jump in density over the contact discontinuity leads to the production of numerical entropy due to the numerical viscosity of the LO flux~\cite{Guermond:2011}. 

Table~\ref{tab:ba5:convergence} shows that all schemes converge at first order. EFL is the most accurate of the schemes up to $N = 1600$, while at $N = 3200$ HLLD-PPM is the most accurate, with EFL and LLF-WENO5Z of comparable accuracy. HLLD-PPM consistently shows the highest convergence order.

\begin{figure*}[!t]
  \centering
  \includegraphics[width=0.97\textwidth]{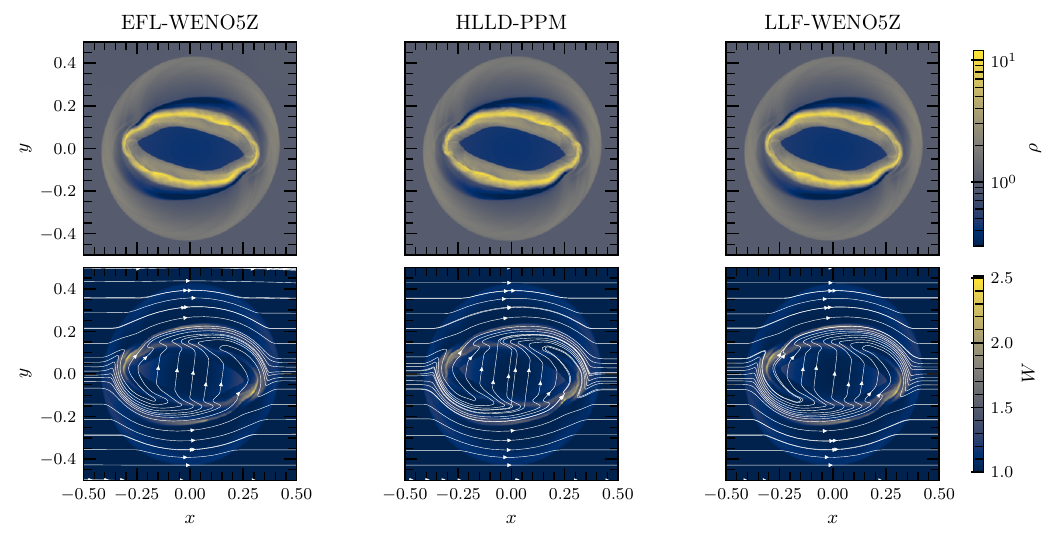}
  \caption{Relativistic magnetized rotor. Numerical solution at $t = 0.4$ with resolution $N = 512^2$. Columns: EFL-WENO5Z (left), HLLD-PPM (center),
    LLF-WENO5Z (right). The first row shows the density profile and the second row shows the magnetic field lines together with the Lorentz factor. All schemes resolve the tilted rotor ellipse, the two compression arcs, and the wound-up field structure.}
  \label{fig:rotor:2d}
\end{figure*}

\begin{figure*}[!t]
  \centering
  \includegraphics[width=0.97\textwidth]{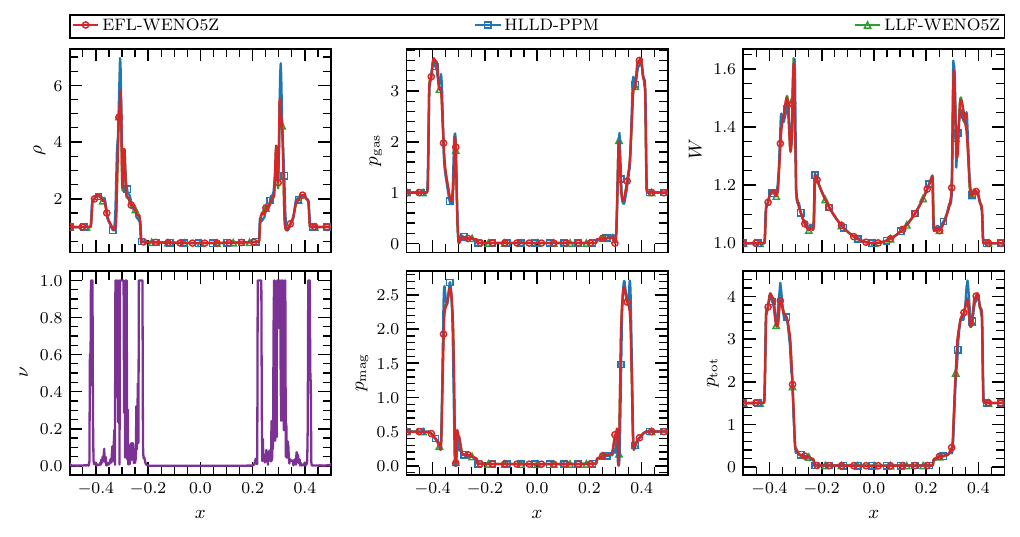}
  \caption{Relativistic magnetized rotor. One-dimensional cuts along $y = 0$ at $t = 0.4$. Panels show from left to right and top to bottom, the rest-mass density $\rho$, gas pressure $p_{\mathrm{gas}}$, Lorentz factor $W$, EFL entropy residual $\nu$, magnetic pressure $p_{\mathrm{mag}} = b^{2}/2$, and total pressure $p_{\mathrm{tot}} = p_{\mathrm{gas}} + p_{\mathrm{mag}}$. Markers represent EFL-WENO5Z (red $\circ$), HLLD-PPM (blue $\square$), and LLF-WENO5Z (green $\triangle$).}
  \label{fig:rotor:slice}
\end{figure*}

\subsection{2D special-relativistic problems}
\label{sec:res:2d}

\subsubsection{Relativistic magnetized rotor}
\label{sec:res:rotor}

Analytic benchmarks are not available for the multidimensional SRMHD problems. Hence, we qualitatively compare the results of the different schemes with the EFL scheme for a series of standard 2D SRMHD tests.

The first test we consider is the classic rotor problem~\cite{DelZanna:2002rv}. The test problem is initialized as a dense circular disk of radius $r_c = 0.1$ and density $\rho_d = 10$ placed inside a static medium of density $\rho_a = 1$. The disk rotates with angular velocity $\omega = 9.95$ and its velocity field $v^i = \omega(-y,x,0)$ reaches $v \simeq 0.995\,c$ at the disk edge, corresponding to $W_{\max} \simeq 10.0$ in the continuum limit. Since the maximum Lorentz factor is reached at $r=r_c$, the numerical maximum is a function of resolution and depends on how well $r=r_c$ is captured by the cell-centered grid \cite{Anton:2009xq}. For the results presented in this work with resolution $512^2$, we obtain $W_{\max} = 9.50$. The gas pressure is uniform $p_{\mathrm{gas}} = 1$ with adiabatic index $\gamma = 5/3$, and the entire domain has a uniform magnetic field $B^x = 1$.

The magnetized rotor is a strong robustness test for the EFL scheme to check whether it is able to resolve the sharp shear layer between the fast-rotating disk and the static ambient medium. Figure~\ref{fig:rotor:2d} shows the rest-mass density profile at $t = 0.4$, for the EFL scheme compared with LLF and HLLD. The centrifugal force causes the initial density profile to evolve into an outward-propagating fast shock, followed by an oblate shell of high density and a rarefaction. The bottom row of Figure~\ref{fig:rotor:2d} shows the winding of the initial magnetic field, which causes the rotor to slow down due to magnetic braking. The Lorentz factor at $t=0.4$ peaks at $W \simeq 2.5$ for all schemes.

In Figure~\ref{fig:rotor:slice}, we show the solution at $t=0.4$ along the $y=0$ slice to highlight the structure of shocks and rarefaction. The entropy residual correctly identifies the sharp gradients and is essentially zero in the smooth inner region. We also observe that LLF-WENO5Z, being more dissipative, underestimates the density in the high-density shell between the shock and rarefaction. This dissipative effect is also present for the EFL scheme due to the LO flux since the entropy residual saturates in the shell.

\begin{figure}[!t]
  \centering
  \includegraphics[width=0.99\columnwidth]{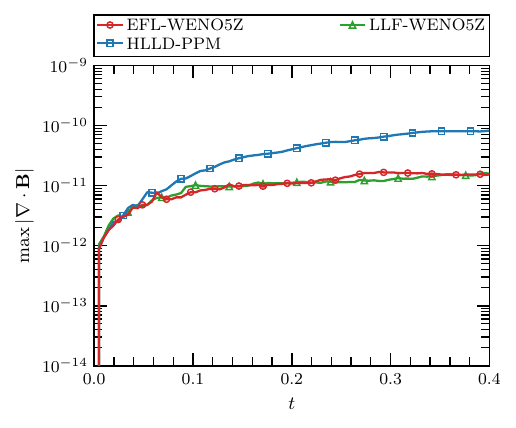}
  \caption{Relativistic magnetized rotor. Evolution of $\max |\nabla \cdot \mathbf{B}|$ at resolution $N = 512^{2}$. All three schemes preserve the divergence constraint during the evolution.}
  \label{fig:rotor:divb}
\end{figure}

Figure~\ref{fig:rotor:divb} shows the maximum of $|\nabla\cdot\mathbf{B}|$ over all cells as a function of time. It grows to about $1.5\times10^{-11}$ for EFL and LLF and to $8\times10^{-11}$ for HLLD by $t = 0.4$. The result shows that the EFL hybridization of magnetic fluxes in Eq.~\eqref{eq:emf_hybrid} remains consistent even as the solution evolves into a complicated structure of shocks and rarefactions.

\subsubsection{Cylindrical explosion}

\label{sec:res:cylblast}
\begin{figure*}[!t]
  \centering
  \includegraphics[width=0.99\textwidth]{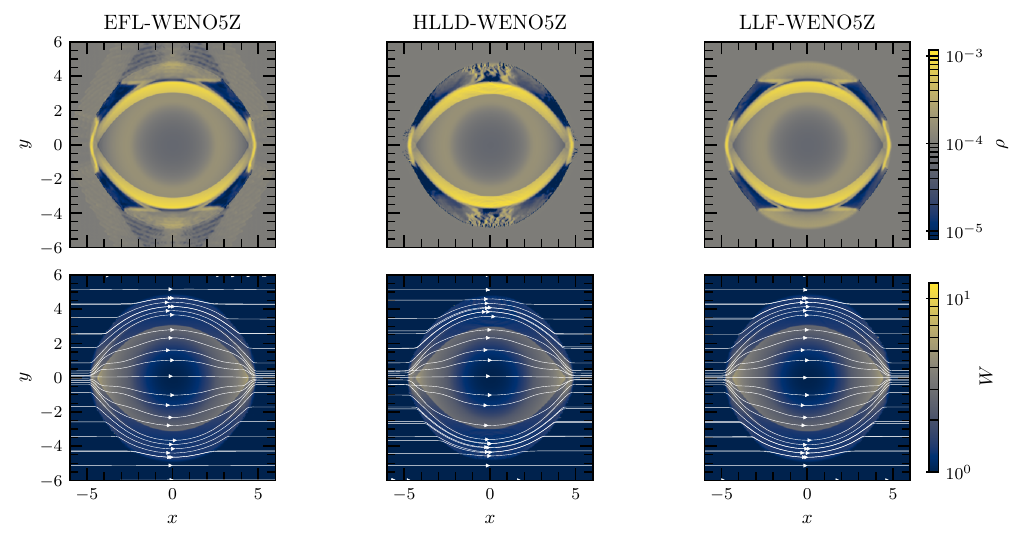}
  \caption{Cylindrical explosion. Numerical solution at $t = 4.0$ with $N=400^2$ on the domain $[-6,6]^2$. The top row shows the density $\rho$ and the bottom row the Lorentz factor $W$ with magnetic field lines (logarithmic color scales), for EFL-WENO5Z (left), HLLD-WENO5Z (center), LLF-WENO5Z (right).}
  \label{fig:cylblast:2d}
\end{figure*}

Next we present the results for the cylindrical explosion test. We adopt the initial conditions of \citet{Komissarov:1999a}. On a Cartesian domain $[-6,6]^2$, a dense circular region of radius $r_{\rm in} = 0.8$ is initialized with density $\rho_{\rm in} = 10^{-2}$ and pressure $p_{\rm in} = 1$, The dense circular region is embedded in a medium of very low density $\rho_{\rm out} = 10^{-4}$ and pressure $p_{\rm out} = 3\times 10^{-5}$. The transition at the boundary between the medium and circular region is smooth and decreases exponentially from $r_{\rm in} = 0.8$ to $r_{\rm out} = 1.0$. The magnetic field is initialized with $B^x = 0.1$ and the velocity is set to zero everywhere. We use the ideal-gas EoS with the adiabatic index $\gamma = 4/3$. The initial configuration of the magnetic field is a strong degeneracy test of the numerical scheme in multiple dimensions. In the $y$-direction there is no normal component of magnetic field (type-I degeneracy) and in the $x$-direction there is no tangential component (type-II degeneracy), which makes the flow in the $x$-direction purely hydrodynamical.

In Figure~\ref{fig:cylblast:2d} we show the density (top row) and Lorentz factor (bottom row) at $t=4.0$. The initial large pressure gradient drives the explosion and the initial discontinuity evolves into an outward-propagating fast shock, a contact discontinuity, and a reverse shock. Note the oblate dense shell, it is caused by the magnetic field, which is not aligned with the shock in the $y$-direction and whose field lines are compressed by the outward-propagating shock. All three schemes recover the same characteristic structure of shocks and magnetic field compression. Differences are visibile in the sharpness of the shock front; the Lorentz factors peak at $W_{\max} \simeq 7.5$ for EFL, $12.3$ for HLLD, and $5.4$ for LLF. The HLLD maximum, however, lies in the noisy part of its shell and does not indicate a sharper shock.

\begin{figure}[!t]
  \centering
  \includegraphics[width=0.99\columnwidth]{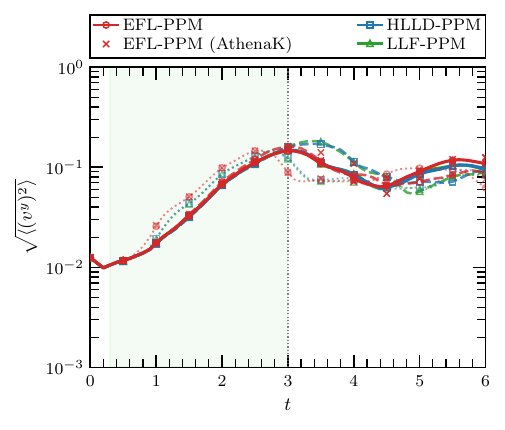}
  \caption{Relativistic magnetized Kelvin--Helmholtz instability. Evolution of the root-mean-square transverse velocity
    component $v^{y}$, for the schemes EFL-PPM (red),
    HLLD-PPM (blue) and LLF-PPM (green); crosses show EFL-PPM with \athenak. Line thickness (dotted thin
    $\to$ dashed $\to$ solid thick) encodes resolution
    ($128\times 256$, $256\times 512$, $512\times 1024$) respectively, and the shaded band marks the linear growth phase.}
  \label{fig:khi:rms_vy}
\end{figure}

\begin{figure*}[!t]
  \centering
  \includegraphics[width=0.97\textwidth]{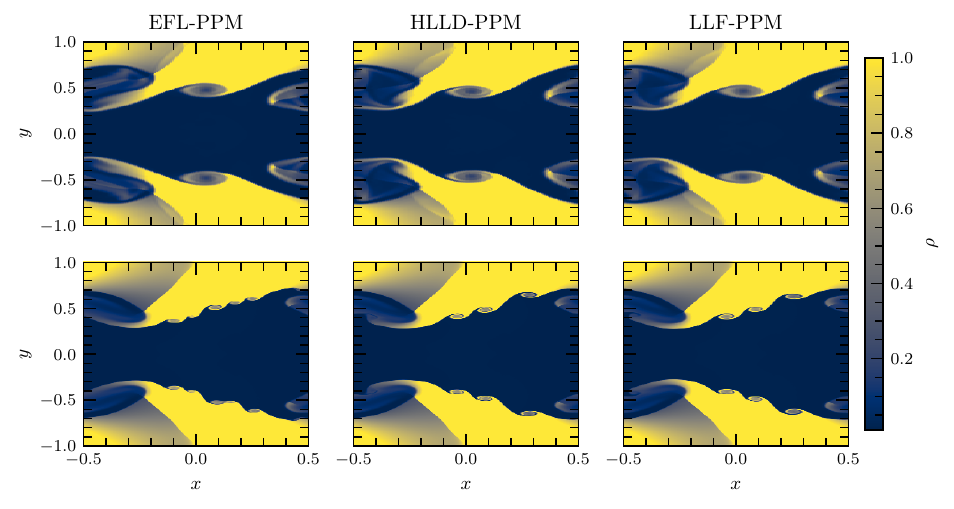}
  \caption{Relativistic magnetized Kelvin--Helmholtz instability. Numerical solution showing the rest-mass density at $t = 3.0$, comparing EFL-PPM, HLLD-PPM and LLF-PPM (left to right) at two resolutions, $128\times 256$ (top) and $512\times 1024$ (bottom). The secondary instabilities shrink, and their number varies, with increasing resolution.}
  \label{fig:khi:resolution}
\end{figure*}
\begin{figure*}[!t]
  \centering
  \includegraphics[width=0.97\textwidth]{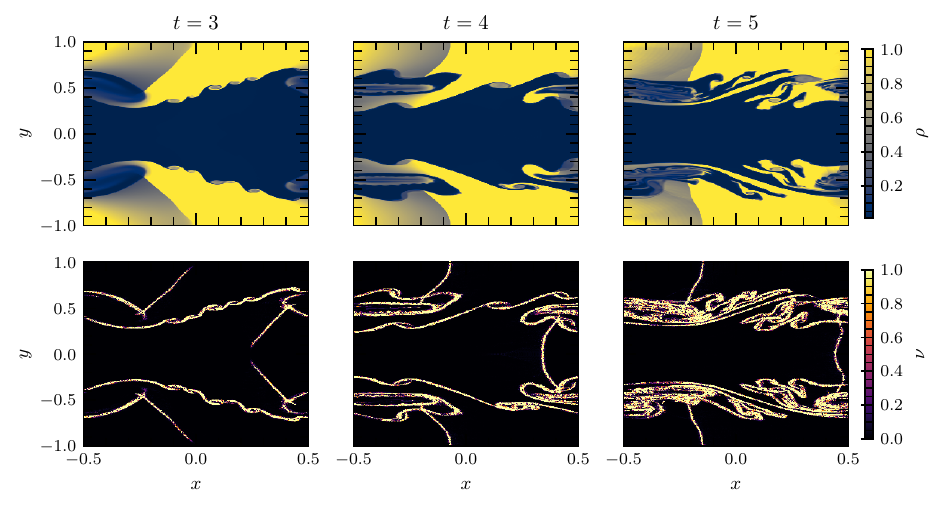}
  \caption{Relativistic magnetized Kelvin--Helmholtz instability. Evolution of the entropy residual $\nu$ (second row) at $t = 3.0$, $4.0$, and $5.0$ compared to the rest-mass density (first row) for the EFL-PPM scheme at resolution $512 \times 1024$. Notice that the sensor activates mainly along the shear-layer interfaces and along shocks crossing the low-density layer, and is essentially zero elsewhere.}
  \label{fig:khi:residual}
\end{figure*}

\subsubsection{Relativistic magnetized Kelvin--Helmholtz instability}
\label{sec:res:khi}

We now analyse the Kelvin--Helmholtz instability (KHI) test. The instability arises at the interface of two fluid streams moving at different velocities. The velocity difference across the $y$-direction creates a shear flow characterized by a contact discontinuity at the interface of the two fluids. To analyze and compare our results we use the same initial conditions as \citet{Beckwith:2011iy} but without their random perturbations. The shear velocity is given as
\be
  v^{x}(y) =
  \begin{cases}
    V_{\rm shear}\, \tanh[(y - \half)/a], & y > 0, \\[2pt]
   -V_{\rm shear}\, \tanh[(y + \half)/a], & y \leq 0,
  \end{cases}
\ee
where $a = 0.01$ is the characteristic thickness of the shear layer and $V_{\rm shear}=0.5$ is the amplitude of the shear velocity. The Lorentz factor is $W = 5/3$. To seed the instability, a single-mode perturbation is added to the transverse component of the velocity, 
\be
  v^{y}(x, y) = \pm A_0 V_{\rm shear} \sin(2\pi x)\,
                \exp\!\left[-\left(\frac{y \mp \half}{\sigma}\right)^{2}\right],
\ee
where the upper (lower) sign applies for $y > 0$ ($y \le 0$). We set $A_0 = 0.1$ for the amplitude of the perturbation and $\sigma = 0.1$ for its characteristic $e$-folding scale. The fluid density is $\rho = 1.0$ for regions with $v^x = 0.5$, and $\rho=0.01$ for regions with $v^x=-0.5$ and it is uniform along the $x$-direction.
The density profile is given as
\be
\rho(y) =
  \begin{cases}
        0.505 + 0.495 \tanh [(y-0.5)/a] \ , \quad y > 0 \\
        0.505 - 0.495 \tanh [(y+0.5)/a] \ , \quad y \leq 0
  \end{cases}.
\ee
The initial pressure is uniform, $p_{\mathrm{gas}}=1.0$, and the adiabatic index is $\gamma = 4/3$. A weak uniform magnetic field $B^{x} = 10^{-3}$ is introduced in the background which remains essentially passive in the linear phase \cite{Radice:2012cu} but is subsequently wound up by the developing vortices in the nonlinear phase.

For this problem, the CFL factor is set to 0.25 and a RK3 time integrator is employed. Periodic boundary conditions are used in all directions on the computational domain $-0.5 \leq x \leq 0.5$, $-1 \leq y \leq 1$. To analyze the results, the EFL scheme is compared with the HLLD and the LLF schemes at the resolutions $128 \times 256$, $256 \times 512$ and $512 \times 1024$. For this test we observed that EFL-WENO5Z becomes unstable at the late vortex-mixing stage but remains stable in the linear growth phase and the initial nonlinear turbulent phase. By contrast, EFL-PPM remains stable throughout the evolution. Therefore, we discuss results obtained with the PPM reconstruction for all schemes.

First, we analyze the linear growth phase of the instability by monitoring the evolution of the RMS value of the transverse velocity component $v^y$ over the whole computational domain. The result is shown in Figure~\ref{fig:khi:rms_vy}. It can be observed that the linear growth phase lasts until $t \approx 3.0$. After this, nonlinearities take over and the system starts to become turbulent. In the linear phase of the instability, the results agree with those of \citet{Beckwith:2011iy}. At the lowest resolution all schemes overestimate the growth rate and saturate earlier. As the resolution is increased, all schemes converge to the same solution.

In Figure~\ref{fig:khi:resolution} we show the density at $t = 3$ for all three schemes at the resolutions $128\times256$ and $512\times1024$. One apparent feature in the solution is the appearance of secondary instabilities. These features were also observed in \citet{Radice:2012cu} and \citet{Beckwith:2011iy}. \citet{Beckwith:2011iy} concluded that these different schemes are converging to different weak solutions, while \citet{Radice:2012cu} argued that these instabilities are not a genuine feature of the solution and are merely an artifact of the nonlinear dissipation mechanism of the different schemes. We also observed that the size and number of the secondary instabilities vary unpredictably for different schemes, and that they shrink as the resolution is increased.

The entropy residual is shown in the bottom row of Fig.~\ref{fig:khi:residual} at different timeslices. The EFL scheme sharply captures the growth of the perturbation at the interface. As the fluid becomes more turbulent, vortex mixing starts, which reduces the sharpness of the fluid interface, but the entropy flux limiter remains robust and correctly tracks and identifies the shear interface.

\begin{figure}[!t]
  \centering
  \includegraphics[width=0.99\columnwidth]{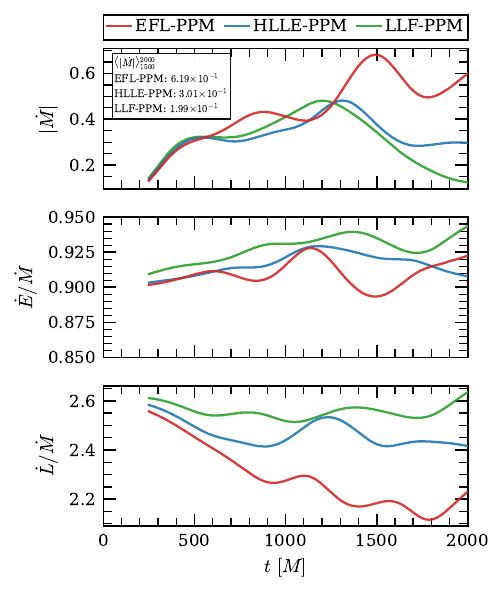}
  \caption{Black-hole+disk system, 2D. (First panel) Evolution of the mass accretion rate $|\dot M|$ through the surface $r_{\rm f}=1.9\,M$; the box inside the panel gives its time average $\langle|\dot M|\rangle_{1500}^{2000}$; (second panel) the specific energy of the accreted matter; (third panel) the specific angular momentum of the accreted matter. All curves are Gaussian-weighted rolling time averages with a standard deviation of $125\,M$, shown from $t = 250\,M$; the ratios are formed from the averaged fluxes. The
  results are shown here for three schemes EFL-PPM (red), HLLE-PPM (blue), and LLF-PPM (green) for the 2D axisymmetric Fishbone--Moncrief magnetized disk around a Kerr black hole with spin $a/M = 0.5$ at resolution $480^2$. All quantities are rescaled to the full azimuthal range of $2\pi$ for comparison, see
  Ref.~\cite{Gammie:2003rj}.}
  \label{fig:fmtorus:horizon_fluxes}
\end{figure}

\begin{figure*}[!t]
  \centering
  \includegraphics[width=0.99\textwidth]{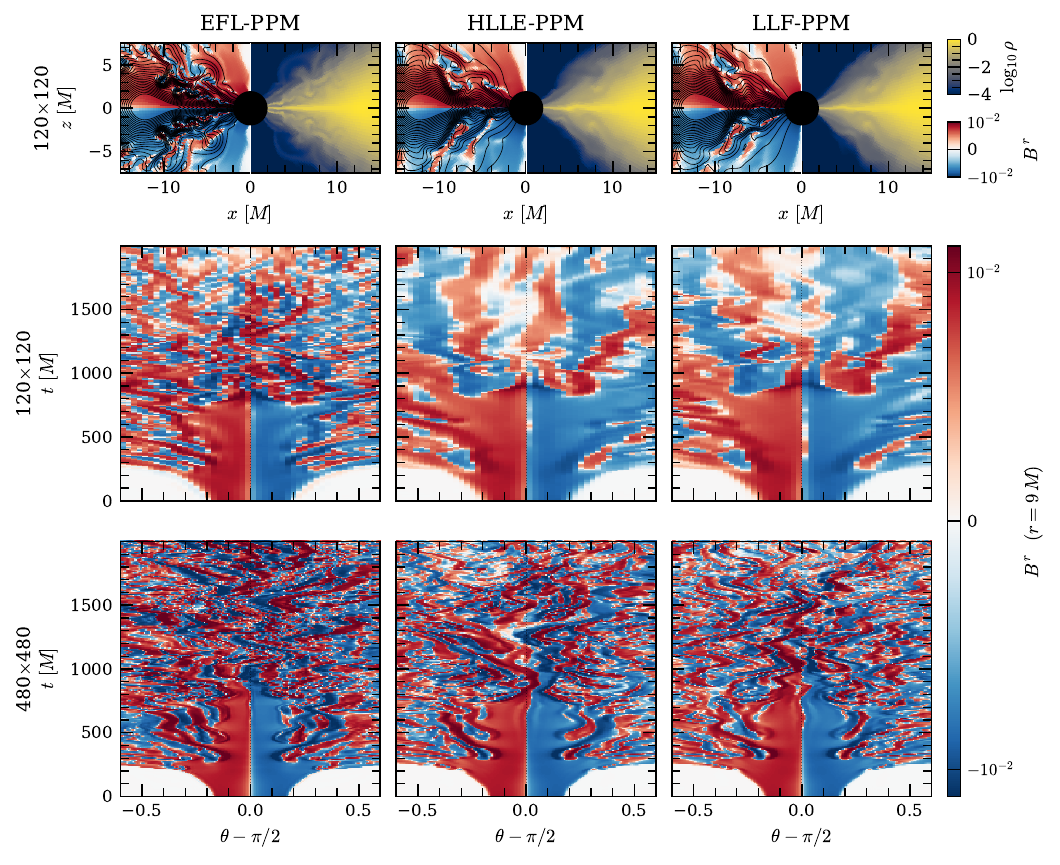}
  \caption{Black-hole+disk system, 2D: MRI-driven field structure for EFL-PPM, HLLE-PPM and LLF-PPM (left to right). (Top) Meridional slices at $t=400\,M$ at resolution $120^2$: radial magnetic field $B^r$ with poloidal field lines (left half) and rest-mass density $\log_{10}\rho$ (right half). (Middle, bottom) Time evolution of $B^r$ along $\theta$ at $r=9\,M$, on the inner side of the initial field loop where the field is vertical, at $120^2$ and $480^2$. The $B^r$ color scales are symmetric logarithmic and linear for $|B^r|<3\times10^{-4}$.}
  \label{fig:fmtorus:channels}
\end{figure*}

\subsection{General-relativistic problems}
\label{sec:res:gr}
\label{sec:torus}

We now demonstrate the EFL scheme for an accretion disk around a Kerr black hole. A standard setup for such simulations is the Fishbone \& Moncrief (FM) disk~\cite{Fishbone:1976}, an exact equilibrium with constant specific angular momentum $\ell = u^t u_\phi$ around a Kerr black hole of mass $M$ and spin parameter $a$. The equilibrium solution is seeded with a weak poloidal magnetic field to trigger the MRI. The problem has been studied with different magnetic-field configurations and black-hole spins in Refs.~\cite{Gammie:2003rj,DeVilliers:2003gy,McKinney:2004ka,Beckwith:2007sr,Noble:2008tm,White:2015omx,EventHorizonTelescope:2019pcy}.

The FM disk is initialized so that its inner edge is at $r_{\rm in} = 6\,M$ and its pressure maximum at $r_{\rm peak} = 12\,M$, where the rest-mass density is normalized to $\rho_{\rm max} = 1$. A poloidal magnetic field confined to the disk, with vector potential $A_\phi \propto \max(\rho/\rho_{\rm max} - 0.2,\ 0)$, seeds the MRI; its strength is set by $p_{\rm max}/(b^2/2)_{\rm max} = 100$, where the two maxima are taken independently over the whole disk. We use an ideal-gas equation of state with adiabatic index $\gamma = 4/3$, and evolve the solution with a third-order Runge--Kutta (RK3) time integrator and a CFL factor of $0.3$.

As noted in Sec.~\ref{sec:meth}, the EFL scheme is implemented in both \athena and \athenak. For this problem, \athena evolves the solution in spherical and \athenak in Cartesian horizon penetrating Kerr--Schild coordinates. We ran the 3D problem with both codes, but evolved it to late times at several resolutions only with \athenak, because such runs are faster than those with \athena. We therefore present two configurations that check complementary aspects of the scheme. The first is an axisymmetric (2D) disk evolved with \athena. In axisymmetry the MRI cannot be sustained~\cite{Balbus:1998ja,Hawley:1999xv}, so the lifetime of the MRI channel modes measures the numerical dissipation of each scheme (Sec.~\ref{sec:torus2d}). The second is a 3D disk evolved with \athenak~\cite{Stone:2024} to $t = 10^4\,M$ at three resolutions, where the MRI drives sustained turbulence and results can be tested for convergence (Sec.~\ref{sec:torus3d}).

We now comment on the behavior of the entropy flux limiter and the treatment of the vacuum region. The GRMHD equations are ill-defined in regions with zero density. Both \athena and \athenak implement the standard approach of introducing a very low-density fluid atmosphere that fills the computational domain outside the disk. We introduce a low-density atmosphere with the power law profile  following~\cite{EventHorizonTelescope:2019pcy}. Specifically, we use $\rho_{\rm atm}(r) = \max(\rho_{\rm floor}, 10^{-5}\, r^{-3/2})$ and $p_{\rm atm}(r) = \max(p_{\rm floor}, 10^{-7}\, r^{-5/2})$, with the floors of each code given in Secs.~\ref{sec:torus2d} and~\ref{sec:torus3d}. The eigenvectors used in the HO scheme also become ill-defined at very low density. Therefore, we turn off the HO contribution in the atmosphere by introducing an atmospheric mask coupled with the entropy flux limiter. We define a density threshold $\rho_{\rm thr} = f_{\rm thr} \rho_{\rm floor}$, where $f_{\rm thr}$ is another free parameter. The threshold is a constant, independent of $r$, and lies above the atmosphere density everywhere in the domain. A grid cell is identified as atmosphere if the fluid density falls below $\rho_{\rm thr}$, and we set its entropy production function to the maximum value, $\nu = 1$. All faces of atmosphere cells then use the low-order flux. We set the value of $f_{\rm thr}$ such that $\rho_{\rm thr} = O(10^{-5})$.

\begin{figure}[!t]
  \centering
  \includegraphics[width=0.99\columnwidth]{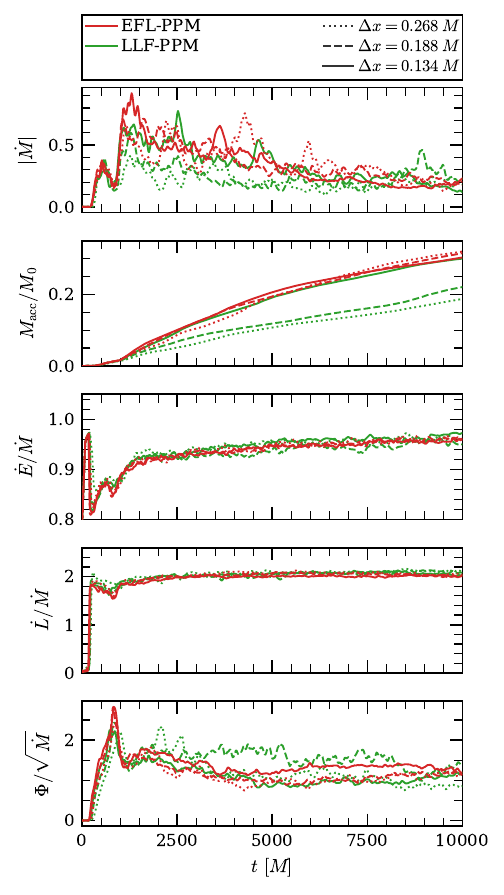}
  \caption{Black-hole+disk system, 3D. Fluxes through the sphere $r_{\rm f} = 2\,M$, Eq.~\eqref{eq:torus_fluxes}: accretion rate $|\dot M|$, accreted mass $M_{\rm acc} = \int_0^t \dot M\,dt$ in units of the initial mass $M_0$ within $r = 50\,M$, specific energy $\dot E/\dot M$ and specific angular momentum $\dot L/\dot M$ of the accreted matter, and normalized magnetic flux $\Phi/\sqrt{\dot M}$, for EFL-PPM (red) and LLF-PPM (green) at the three resolutions (line style; $\Delta x$ is the cell size in the inner disk body, $|x|,|y|,|z| \le 15\,M$). Except for $M_{\rm acc}$, the curves are Gaussian-weighted rolling time averages with a standard deviation of $25\,M$.}
  \label{fig:fmtorus3d:fluxes}
\end{figure}

\begin{figure*}[!t]
  \centering
  \includegraphics[width=0.99\textwidth]{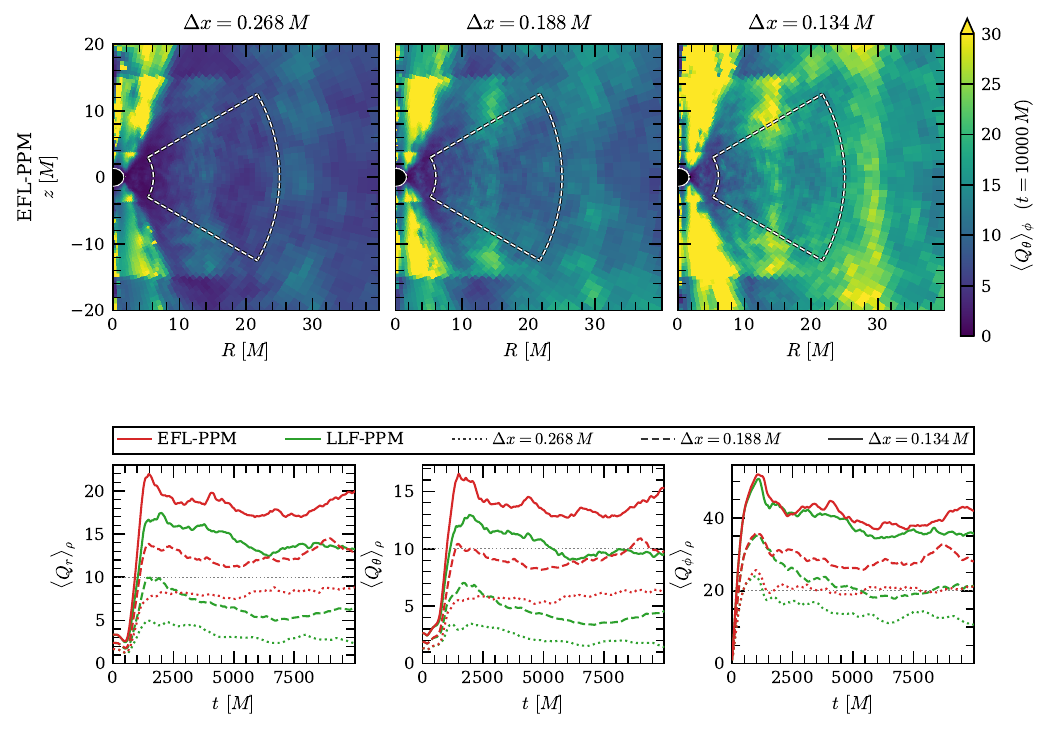}
  \caption{Black-hole+disk system, 3D. MRI quality factors. (Top) $\phi$-averaged, density-weighted quality factor
  $\langle Q_\theta\rangle_\phi$ in the meridional plane at $t = 10^4\,M$ for EFL-PPM at the three resolutions, against the
  cylindrical radius $R = \sqrt{r^2+a^2}\sin\theta$; the dashed line encloses the disk region $6\,M\le r\le 25\,M$,
  $|\theta-\pi/2|<30^\circ$, and the color scale saturates at $Q_\theta = 30$. The steps in $Q_\theta$, e.g.\ at $|z| = 15\,M$,
  mark the boundaries of the mesh-refinement levels, across which $\Delta x$ doubles. (Bottom) Time evolution of the
  density-weighted averages $\langle Q_r\rangle_\rho$, $\langle Q_\theta\rangle_\rho$ and $\langle Q_\phi\rangle_\rho$ over the disk region for
  EFL-PPM (red) and LLF-PPM (green) at the three resolutions (line style), Gaussian-weighted rolling time averages with a standard deviation of $25\,M$; the dotted lines mark
  $Q = 10$, $10$ and $20$.}
  \label{fig:fmtorus3d:mri_quality}
\end{figure*}

\subsubsection{2D axisymmetric disk}

\label{sec:torus2d}

We define the initial conditions for a black hole with spin $a/M = 0.5$ following~\citet{Gammie:2003rj} on spherical 2D grids of $120^2$, $240^2$ and $480^2$ in \athena, which are logarithmic in radius from $r_{\rm min} = 1.78\,M$ to $r_{\rm max} = 40\,M$ and uniform in $\theta \in [0, \pi]$, and we evolve the solution until $t=2000\,M$. The atmosphere floors are $\rho_{\rm floor} = 4\times 10^{-8}$ and $p_{\rm floor} = 10^{-11}$, and in addition we impose $b^2/\rho \le 100$, $\beta \ge 10^{-3}$ and a Lorentz factor $W \le 50$; with $f_{\rm thr}=10^3$ the atmospheric mask threshold is $\rho_{\rm thr} = 4\times10^{-5}$.

In Figure~\ref{fig:fmtorus:horizon_fluxes} we present the mass accretion rate, specific energy and angular momentum of accreted matter at resolution $480^2$, obtained just outside the horizon, which is located at $r_{\rm h}=1.866\,M$, at radius $r_{\rm f}=1.9\,M$.
The definition of these integrals are provided in Appendix.~\ref{app:torus_diagnostics}.
Initially the accretion rate is almost negligible. Over the course of approximately one orbital period (which is about $t\approx264\,M$ at the pressure maximum, $r = 12\,M$) the MRI develops and distorts the initial equilibrium disk. This produces a spike in the accretion rate. Until $t\approx1250\,M$ the accretion rates of all schemes are comparable: the time average over $t\in[250,1250]\,M$ is $\langle |\dot M|\rangle_{250}^{1250}\approx0.35\,\rho_{\rm max}M^2$ for all schemes, within $10\%$ (Appendix~\ref{app:torus_diagnostics}). After that, the accretion rate of EFL stays high, while those of HLLE and LLF decline: over $t\in[1500,2000]\,M$ the average accretion rate of EFL is about $2$ and $3$ times higher than for HLLE and LLF, respectively (top panel of Fig.~\ref{fig:fmtorus:horizon_fluxes}). The specific energy and angular momentum crossing into the horizon are comparable to the results presented by \citet{Gammie:2003rj}.

The higher accretion rate for EFL is physically motivated and is a consequence of using a high-order scheme in the disk. In GRMHD the magnetic field is frozen into the fluid, and at a given resolution EFL better resolves the flow compared to the other schemes and hence the coupled magnetic-field evolution and MRI dynamics. In 2D axisymmetric disk simulations, the accretion occurs through MRI channel modes, which ultimately decay due to the numerical dissipation of the scheme. Once the channels decay, Cowling's anti-dynamo theorem for axisymmetric flow prevents any MRI regeneration, and ultimately accretion diminishes~\cite{Balbus:1998ja,Hawley:1999xv}. Because EFL is less dissipative, the channels are better captured and preserved, and the accretion is sustained for a longer duration. This is visible in the top row of Figure~\ref{fig:fmtorus:channels}, where we present the density alongside the radial magnetic field $B^r$ and the poloidal field lines at $t = 400\,M$, when the MRI is fully established for all schemes. At $120^2$, EFL captures the fine structure of the MRI-driven field, with repeated reversals of the sign of $B^r$ and strongly bent field lines. On the contrary, HLLE and LLF, being more diffusive, dissipate them.

Another way to observe the channel structure of the solution is through the radial component of the magnetic field $B^{r}$ in the inner part of the disk, where the initial field crosses the midplane vertically and the axisymmetric MRI modes reverse the sign of $B^r$ along $\theta$. The lower rows of Figure~\ref{fig:fmtorus:channels} show the time evolution of $B^{r}$ at $r = 9\,M$. Notice that at $120^2$, EFL sustains the channel structure, while HLLE and LLF dissipate it into a few broad patches after $t\approx1000\,M$. At $480^2$, HLLE and LLF show a similar pattern of fine MRI structure, and accretion rates comparable to EFL at half that resolution. We find $\langle|\dot M|\rangle_{300}^{2000} = 0.35$ and $0.33$, respectively, against $0.37$ for EFL at $240^2$. At $240^2$ they give $0.26$ and $0.23$, against $0.26$ for EFL at $120^2$. This shows the efficiency of EFL in capturing and sustaining the MRI and accretion dynamics even at relatively low resolution. In all 2D runs, $\max|\nabla\cdot\mathbf{B}|$ stays below $3\times10^{-12}$, for all three schemes.

\begin{figure}[!t]
  \centering
  \includegraphics[width=0.99\columnwidth]{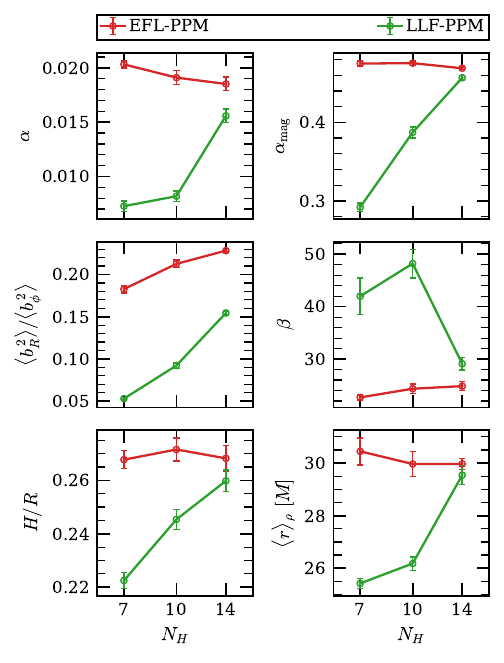}
  \caption{Black-hole+disk system, 3D. Disk averages against $N_H$, the smallest number of cells per nominal disk scale height
  ($7$, $10$ and $14$ for $\Delta x = 0.268$, $0.188$ and $0.134\,M$), for EFL-PPM (red) and LLF-PPM (green): stress parameter
  $\alpha$, $\alpha_{\rm mag}$, $\langle b_R^2\rangle/\langle b_\phi^2\rangle$, plasma parameter $\beta$, disk thickness $H/R$
  and mean radius $\langle r\rangle_\rho$ (Appendix~\ref{app:torus_diagnostics}). Each quantity is averaged over the disk at every output time and then over $t\in[5000,10^4]\,M$; the error
  bars are $\sigma/\sqrt{5}$, with $\sigma$ the standard deviation of the five averages over consecutive $1000\,M$ intervals.}
  \label{fig:fmtorus3d:convergence}
\end{figure}

\begin{figure*}[!t]
  \centering
  \includegraphics[width=0.99\textwidth]{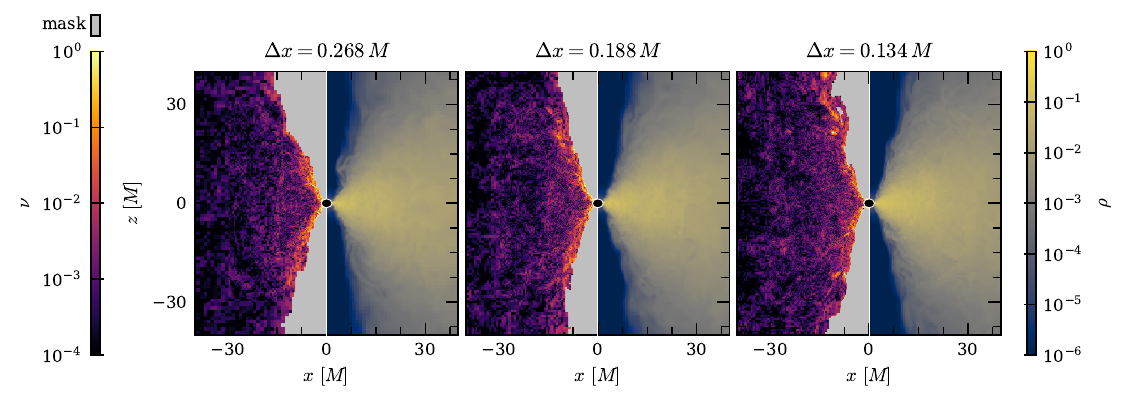}
  \caption{Black-hole+disk system, 3D. Meridional slices $y = 0$ at $t = 10^4\,M$ for EFL-PPM at the three resolutions, every
  meshblock at its own resolution. Left half: the entropy residual $\nu$ used by the scheme, capped at $1$. The atmosphere mask is gray ($\nu = 1$). Right half:
  rest-mass density $\rho$. The black ellipse marks the horizon.}
  \label{fig:fmtorus3d:er_density}
\end{figure*}

\subsubsection{3D disk}
\label{sec:torus3d}

The 3D problem is set up following~\citet{EventHorizonTelescope:2019pcy}, for a fast rotating black hole with spin $a/M = 0.9375$, on a Cartesian grid $[-120\,M, 120\,M]^3$ with five levels of static mesh refinement. The first refinement level covers the whole domain, and the others are nested cubic boxes of half-width $60$, $30$, $15$ and $3.75\,M$. Cells with $r \le M$ inside the horizon ($r_{\rm h} = 1.348\,M$) are excised. As in~\citet{EventHorizonTelescope:2019pcy}, the gas pressure is perturbed by uniform random noise of up to $2\%$ to break the axisymmetry. We consider three resolutions with cell sizes $\Delta x = 0.268$, $0.188$ and $0.134\,M$
in the inner disk body ($|x|,|y|,|z| \le 15\,M$), which resolve the nominal disk scale height ($H/R = 0.25$) on the midplane by at least $7$, $10$ and $14$ cells at $r \ge 7.5\,M$; within each refinement level this number grows linearly with $r$, and it halves where $\Delta x$ doubles. The measured disk thickness of the EFL runs, $H/R \approx 0.27$, is close to this nominal value. The atmosphere floors are $\rho_{\rm floor} = 10^{-10}$ and $(p_{\rm gas}/\rho)_{\rm floor} = 10^{-6}$, and in addition we impose $B^2/D \le 100$, the \athenak counterpart of the ceiling on $b^2/\rho$, with $D$ the conserved rest-mass density, and a Lorentz factor $W \le 50$; with $f_{\rm thr} = 2.83\times10^5$ the atmospheric mask threshold is $\rho_{\rm thr} = 2.83\times10^{-5}$.

We evolve the disk until $t = 10^4\,M$ and consider the average quantities as before (see Appendix~\ref{app:torus_diagnostics}) over $t\in[5000,10^4]\,M$, at cadence of $20\,M$. We compare EFL-PPM with LLF-PPM. To keep the update robust in the strongly magnetized, low-density gas near the horizon, we also use the first-order flux correction of \athenak (Sec.~\ref{sec:meth:athenak}). It remains nearly dormant, acting on fewer than $1.5\times10^{-4}$ of the cells per substep, at nearly the same rate in both schemes.

Figure~\ref{fig:fmtorus3d:fluxes} shows the fluxes through $r_{\rm f} = 2\,M$, just inside the ISCO ($r_{\rm ISCO} = 2.044\,M$); the horizon, $r_{\rm h} = 1.348\,M$, lies only $0.35\,M$ outside the excised region, fewer than three cells of the innermost box ($0.134\,M$) in the run with $\Delta x = 0.268\,M$. In all six runs the MRI saturates by $t\approx2000\,M$ and the disk settles into turbulent accretion. The specific energy and angular momentum of the accreted matter are nearly the same for both schemes at every resolution, $\dot E/\dot M = 0.95$--$0.96$ and $\dot L/\dot M = 2.01$--$2.10$, and the normalized magnetic flux $\Phi/\sqrt{\dot M} \approx 1$--$1.4$ lies far below the value $\approx 15$ of a magnetically arrested disk~\cite{EventHorizonTelescope:2019pcy}, as expected for the weak initial magnetic field. To get a better sense of the mass accretion rate, we compare its time integral, the accreted mass (second panel of Fig.~\ref{fig:fmtorus3d:fluxes}): by $t = 10^4\,M$ EFL has accreted $30$--$32\%$ of the initial mass within $r = 50\,M$ at all three resolutions, while LLF accretes $19$, $22$ and $30\%$ at the three increasing resolutions, respectively, and reaches EFL only at $\Delta x = 0.134\,M$. 

Figure~\ref{fig:fmtorus3d:mri_quality} shows the MRI quality factors. At every resolution EFL has the larger quality factors, $\langle Q_\theta\rangle_\rho = 6.0$, $9.3$ and $13.4$ against $1.8$, $3.9$ and $9.6$ for LLF, and they stay at their saturated values until the end of the run, while those of LLF decay. Using the reference values $\langle Q_\theta\rangle_\rho\gtrsim10$ together with $\langle Q_\phi\rangle_\rho\gtrsim20$ of~\citet{Hawley:2011tq}, EFL resolves the MRI at the finest resolution and nearly at the intermediate one ($\langle Q_\theta\rangle_\rho = 9.3$, $\langle Q_\phi\rangle_\rho = 28.6$), as opposed to LLF, which resolves it only marginally at the finest ($\langle Q_\theta\rangle_\rho = 9.6$, $\langle Q_\phi\rangle_\rho = 35.7$). At $\Delta x = 0.268\,M$ the value $\langle Q_\theta\rangle_\rho = 6.0$ of EFL is below this criterion, but its field is already that of its finest run: since $Q\propto1/\Delta x$ for a given field, $Q\,\Delta x$ measures the field strength, which changes by at most $12\%$ for EFL but grows up to $2.6$ times for LLF: the field strength is nearly converged for EFL already at $\Delta x = 0.268\,M$, but not yet for LLF.

To quantify the faster convergence of EFL, Figure~\ref{fig:fmtorus3d:convergence} shows the disk averages against $N_H$, the smallest number of cells per nominal disk scale height. This is a measure of resolution used in convergence studies of MRI turbulence~\cite{Hawley:2011tq,Hawley:2013lga}. For EFL all averages change by less than $10\%$ between $N_H = 7$ and $14$, except $\langle b_R^2\rangle/\langle b_\phi^2\rangle$, which rises from $0.18$ to $0.23$. For LLF, $\alpha$ doubles, $\alpha_{\rm mag}$ rises from $0.29$ to $0.46$ and $\langle b_R^2\rangle/\langle b_\phi^2\rangle$ from $0.05$ to $0.15$, and at $N_H = 7$ its disk is thinner and more compact than that of EFL, with $H/R = 0.22$ against $0.27$ and $\langle r\rangle_\rho = 25$ against $30\,M$. EFL's values are closely comparable to those of resolved MRI turbulence, $\alpha_{\rm mag} = 0.47$--$0.48$ against $\approx 0.45$ and $\langle b_R^2\rangle/\langle b_\phi^2\rangle = 0.18$--$0.23$ against $\approx 0.2$, which the global convergence study of~\citet{Hawley:2013lga} reaches above about $20$ and $35$ cells per scale height, respectively. LLF approaches them only at $N_H = 14$. EFL's disk thickness also lies in the range $H/R = 0.25$--$0.3$ found by~\citet{EventHorizonTelescope:2019pcy} for $10\,M \le r \le 50\,M$. \citet{EventHorizonTelescope:2019pcy} report that $\alpha$ keeps rising weakly with resolution up to $\sim1024^3$ cells, whereas for EFL it does not.

In none of the convergence metrics discussed above does LLF at $N_H = 14$ reach the value of EFL at $N_H = 7$: EFL is equivalent to LLF on a grid more than twice as fine, with an equivalent-resolution factor $k > 2$, and an extrapolation of the LLF values gives $k\approx2.2$--$2.4$ (Appendix~\ref{app:torus_diagnostics}). Halving the cell size multiplies the number of cell updates by $16$ (eight times the cells and twice the steps, since the global time step of \athenak is set by the smallest cells), while an EFL step costs $1.8$--$2.4$ times an LLF step on the same grid (Appendix~\ref{app:torus_cost}): EFL at $N_H = 7$ took $52$ GPU hours to reach $t = 10^4\,M$, a quarter of the $207$ GPU hours of LLF at $N_H = 14$.
Finally, Figure~\ref{fig:fmtorus3d:er_density} compares the density of the disk at the final time with the entropy residual $\nu$, which shows that the flux limiter keeps the disk ($6\,M\le r\le25\,M$, $|\theta-\pi/2|<30^\circ$) on the high-order flux. The low-order flux enters near the horizon, where about half of the gas inside $r = 3\,M$ has $\nu > 0.1$, along the boundary of the low-density funnel, and in the atmosphere through the mask.

\section{Conclusion}
\label{sec:con}

In this work we extended the entropy flux limiter (EFL) scheme~\cite{Guercilena:2016fdl,Doulis:2022vkx} to relativistic magnetohydrodynamics.

We introduced two new elements. First, the electric fields of the constrained-transport scheme are hybridized with the same limiter as the hydrodynamics fluxes, and the edge electric fields are upwinded with the hybridized mass flux, so that the magnetic field stays divergence-free to round-off. Second, the high-order flux is built on the full characteristic decomposition of the seven-wave GRMHD system, using the renormalized eigenvectors of~\citet{Anton:2009xq}, which remain well defined in the degenerate cases. In general relativity it is evaluated in the local orthonormal frame of each cell face~\cite{Anton:2005gi,White:2015omx}. EFL-CT is implemented in the \athena and \athenak codes.

We performed special-relativistic tests to show that the scheme delivers the high-order flux where the flow is smooth and remains robust at discontinuities, and compared its performance to standard LLF and HLLD solvers. For the large-amplitude Alfv\'en wave EFL converges at fifth order in one dimension; in two dimensions the second-order constrained transport limits all schemes to second order, but EFL remains the most accurate scheme. In the shock tubes the entropy residual identifies the shocks and EFL captures the full wave structure. The magnetized rotor and the cylindrical explosion, with strong shocks, high Lorentz factors and degenerate field configurations, evolve stably with the hybridized electric fields, although at strong shocks EFL falls back to the low-order flux and inherits its dissipation. We also presented the astrophysically relevant Kelvin--Helmholtz instability test, whose linear growth agrees with~\citet{Beckwith:2011iy}. The entropy residual tracks the shear layer even in the nonlinear vortex mixing phase, and EFL remains stable.

Finally, as an astrophysical application, we applied the EFL-CT to a magnetized accretion disk around a Kerr black hole. This problem shows the benefit of the scheme for MRI-driven turbulence. In axisymmetry, EFL sustains the MRI channel modes, while LLF and HLLE need twice the resolution for a comparable accretion rate. In three dimensions, we evolved the disk for $10^4\,M$, about $37$ orbits at the pressure maximum. EFL resolves the MRI better than LLF at every resolution and converges faster. On the coarsest grid it already reaches the values of resolved MRI turbulence, which LLF does not reach even on a grid twice as fine.

The computational cost of an EFL step is about $1.8$--$2.4\times$ larger than an LLF step. EFL computes both the low-order and the high-order flux; the high-order flux requires the characteristic decomposition with numerically inverted eigenvectors, and the frame transformation at every face. Nevertheless, EFL remains cost-effective, delivering results of comparable quality to LLF at more than twice the resolution in the three-dimensional applications considered here.
There is further room to optimize the implementation, in particular the characteristic decomposition, which is the most expensive part of the high-order flux.
A robust analytical set of GRMHD eigenvectors, which to our knowledge is not available, would further reduce the cost.

The ability to resolve MRI turbulence on coarse grids makes EFL-CT attractive wherever under-resolved magnetic instabilities limit current simulations. More generally, EFL-CT brings the accuracy of a high-order characteristic flux to GRMHD while keeping the robustness of the low-order scheme at shocks and a divergence-free magnetic field. Magnetized neutron-star mergers, where the Kelvin--Helmholtz instability at the shear layer and the MRI in the remnant amplify the field, the long-term evolution of the accretion disks of merger remnants and collapsars and jets simulations are some of the potential applications of our scheme in numerical relativity.

\begin{acknowledgments}
  SB acknowledges funding from
  the EU Horizon under ERC Consolidator Grant no. InspiReM-101043372.
  WC is supported by a Royal Society University Research Fellowship (URF\textbackslash R1\textbackslash 261458).

  Computations were performed on the ARA cluster at Friedrich Schiller University Jena and on SuperMUC-NG Phase 2 at Leibniz Supercomputing Centre. The authors gratefully acknowledge the Gauss Centre for Supercomputing e.V. (\url{www.gauss-centre.eu}) for funding this project by providing computing time on the GCS Supercomputer SuperMUC-NG Phase 2 at Leibniz Supercomputing Centre (\url{www.lrz.de}) through projects \texttt{pn67xo} and \texttt{pn46wo}. The ARA cluster is funded in part by DFG grants INST 275/334-1 FUGG and INST 275/363-1 FUGG, and ERC Starting Grant, grant agreement no. BinGraSp-714626.
\end{acknowledgments}

\appendix

\section{Analysis of the black-hole+disk system}
\label{app:torus_diagnostics}
The analysis is carried out in the Kerr--Schild coordinates $(t, r, \theta, \phi)$. \athena evolves the 2D runs directly in these coordinates. \athenak evolves the 3D runs in Cartesian Kerr--Schild coordinates, $x + i y = (r + i a)\sin\theta\, e^{i\phi}$, $z = r\cos\theta$; there each cell is assigned its $(r, \theta, \phi)$, and its velocity and magnetic field are transformed to spherical Kerr--Schild components with the Jacobian $\partial(r,\theta,\phi)/\partial(x,y,z)$ before the analysis.

\paragraph{Accretion.} The fluxes of rest mass, energy and angular momentum and the magnetic flux through a sphere of radius $r_{\rm f}$ near the horizon are~\cite{EventHorizonTelescope:2019pcy}
\begin{align}
  \dot M &= -\int\!\!\int \rho\, u^r \sqrt{-g}\, d\theta\, d\phi , \nonumber\\
  \dot E &= \int\!\!\int T^r{}_t \sqrt{-g}\, d\theta\, d\phi , \nonumber\\
  \dot L &= -\int\!\!\int T^r{}_\phi \sqrt{-g}\, d\theta\, d\phi , \nonumber\\
  \Phi &= \frac{1}{2}\int\!\!\int |B^r| \sqrt{-g}\, d\theta\, d\phi ,
  \label{eq:torus_fluxes}
\end{align}
with the signs chosen such that $\dot M$, $\dot E$ and $\dot L$ are positive for inflow. We report the specific energy $\dot E/\dot M$ and the specific angular momentum $\dot L/\dot M$ of the accreted matter, and the normalized magnetic flux $\phi = \Phi/\sqrt{\dot M}$.

\paragraph{MRI quality factors.} To quantify the MRI resolution, we compute the MRI quality factors, $Q^{(i)}=\lambda^{(i)}/\Delta x^{(i)}$, i.e.\ the number of cells per wavelength of the fastest-growing MRI mode, following \citet{EventHorizonTelescope:2019pcy}, with $\lambda^{(i)}=2\pi|b^{(i)}|/(\sqrt{\rho h+b^2}\,\Omega)$ and $\Omega=u^\phi/u^t$, where the field component $b^{(i)}$ and the cell size $\Delta x^{(i)}$ are measured in the fluid frame, with the tetrad boosted from the locally non-rotating frame. On the spherical-polar grid of \athena, $\Delta x^{(i)} = e^{(i)}{}_\mu \Delta x^\mu$ projects the cell edge along coordinate $i$ onto the tetrad basis $e^{(i)}$. On the cubic cells of side $\Delta x$ of \athenak we use $\Delta x^{(i)} = \Delta x\, [\sum_{j} (e^{(i)}{}_j)^2 ]^{1/2}$, summed over the Cartesian components $j = x, y, z$; this equals the projection of the cell edge whenever $e^{(i)}$ lies along a grid axis, and does not depend on the azimuthal orientation of the cells.

\paragraph{Averages.} We denote by
\begin{equation}
  \langle X\rangle = \frac{\int X\,\sqrt{-g}\, d^3x}{\int \sqrt{-g}\, d^3x} , \qquad
  \langle X\rangle_\rho = \frac{\langle \rho X\rangle}{\langle\rho\rangle} ,
  \label{eq:torus_averages}
\end{equation}
the volume average and the density-weighted average of a quantity $X$, taken over the disk region $6\,M\le r\le25\,M$, $|\theta-\pi/2|<30^\circ$ unless stated otherwise, and by $\langle X\rangle_\phi$ the density-weighted average over $\phi$ at fixed $r$ and $\theta$. The time average over $t\in[t_1,t_2]$ is denoted by $\langle X\rangle_{t_1}^{t_2}$; it is the mean over the outputs in that window, which are written every $10\,M$ in 2D and $20\,M$ in 3D. The values quoted for the 3D runs are time averages over $t\in[5000,10^4]\,M$ unless stated otherwise, and their error bars are $\sigma/\sqrt{5}$, with $\sigma$ the standard deviation of the averages over the five consecutive $1000\,M$ intervals. To compare the schemes across resolutions we use an equivalent-resolution factor $k$~\cite{Hawley:2013lga}: EFL on a grid of spacing $\Delta x$ is equivalent to LLF on spacing $\Delta x/k$ when LLF needs that refinement to reach the time-averaged value of a quantity obtained with EFL.

\paragraph{Stresses and disk structure.} The angular momentum transport is measured by the stress parameter~\cite{EventHorizonTelescope:2019pcy}
\begin{equation}
  \alpha = \frac{\langle -b^{(r)} b^{(\phi)}\rangle}{\langle p_{\rm gas} + b^2/2\rangle} ,
  \label{eq:torus_alpha}
\end{equation}
the ratio of the volume averages of the fluid-frame Maxwell stress and of the total pressure; outside $r \approx 2\,M$ the fluid-frame stress agrees within a few percent with the stress in the Kerr--Schild coordinate frame~\cite{EventHorizonTelescope:2019pcy}. The structure of the turbulent field is measured by the ratio of the Maxwell stress to the magnetic pressure,
\begin{equation}
  \alpha_{\rm mag} = \frac{-2\langle b_R\, b_\phi\rangle}{\langle b^2\rangle} ,
  \label{eq:torus_alpha_mag}
\end{equation}
and by the ratio $\langle b_R^2\rangle/\langle b_\phi^2\rangle$ of radial to azimuthal magnetic energy~\cite{Hawley:2011tq}, with
\begin{equation}
  b_R = \sin\theta\, b^{(r)} + \cos\theta\, b^{(\theta)} , \qquad b_\phi = b^{(\phi)}
  \label{eq:torus_bR}
\end{equation}
the cylindrical radial and the azimuthal components of the field in the fluid frame. Well-resolved three-dimensional MRI turbulence gives $\alpha_{\rm mag} \approx 0.45$ and $\langle b_R^2\rangle/\langle b_\phi^2\rangle \approx 0.2$~\cite{Hawley:2013lga}, and lower values indicate an under-resolved MRI~\cite{Hawley:2011tq,Hawley:2013lga}. We also report the plasma parameter $\beta = \langle p_{\rm gas}\rangle/\langle b^2/2\rangle$, the disk thickness $H/R = \langle |\pi/2 - \theta|\rangle_\rho$ over $6\,M\le r\le25\,M$ at all $\theta$~\cite{EventHorizonTelescope:2019pcy}, and the mean radius $\langle r\rangle_\rho$ over $r < 50\,M$ at all $\theta$, which measures the spreading of the disk.

\section{Computational cost of the 3D runs}
\label{app:torus_cost}

\begin{figure}[!t]
  \centering
  \includegraphics[width=0.99\columnwidth]{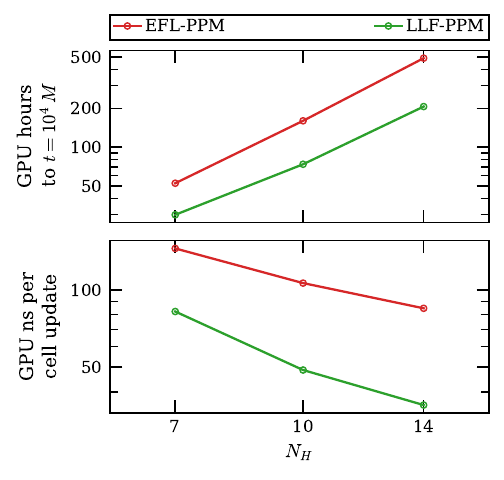}
  \caption{Black-hole+disk system, 3D. Cost of EFL-PPM (red) and LLF-PPM (green) against $N_H$, on two NVIDIA A100 GPUs.
  Top: GPU hours to $t = 10^4\,M$. Bottom: GPU time per cell update.}
  \label{fig:fmtorus3d:cost}
\end{figure}

All six 3D runs used two NVIDIA A100 GPUs and the same $1912$ meshblocks, of $14^3$, $20^3$ and $28^3$ cells at $N_H = 7$, $10$ and $14$. To $t = 10^4\,M$, EFL took $52$, $160$ and $491$ GPU hours and LLF $30$, $74$ and $207$ (Fig.~\ref{fig:fmtorus3d:cost}). Halving the cell size multiplies the number of cell updates by $16$, but the GPU hours grew only by factors of $9.4$ for EFL and $6.9$ for LLF, because the time per cell update falls as each GPU holds more cells. The gain is smaller for EFL, which computes the characteristic decomposition for the high-order flux in addition to the low-order flux, so that an EFL step costs $1.76$, $2.18$ and $2.38$ times an LLF step at the three resolutions.

\bibliographystyle{apsrev4-1}

\end{document}